\documentclass[aps,prd,reprint,onecolumn,11pt,notitlepage,nofootinbib]{revtex4-2}
\usepackage{placeins}
\usepackage[utf8]{inputenc}
\usepackage[english]{babel}
\usepackage{xurl}

\usepackage{amsmath,amssymb,amsthm}
\usepackage{slashed}
\usepackage{bm}
\usepackage{graphicx}
\usepackage{booktabs}
\usepackage{tikz}
\usetikzlibrary{decorations.pathmorphing,babel}

\usepackage{hyperref}
\hypersetup{hidelinks}

\begin{document}

\title{Xenon Recoil Spectra from Anapole Dark Matter:
Mass and Halo Dependence}
\author{J. Gamboa}
\email{jorge.gamboa@usach.cl}

\affiliation{
Departamento de Física,
Universidad de Santiago de Chile,
Santiago 9170020, Chile
}
\author{F. M\'endez}
\email{fernando.mendez@usach.cl}

\affiliation{
Departamento de Física,
Universidad de Santiago de Chile,
Santiago 9170020, Chile
}
\author{N. Arellano}
\email{nattapia@uchile.cl}

\affiliation{Departamento de Física, Facultad de Ciencias, Universidad de Chile, Casilla 653, Santiago, Chile 7800024}

\begin{abstract}
We investigate xenon nuclear recoils induced by Majorana dark matter
coupled axially to a massive dark photon kinetically mixed with the electromagnetic field. Using isotope-resolved nuclear responses, we
examine the dependence of the recoil spectrum on both dark-sector
masses and the incident speed distribution. For the reference masses
$m_\chi=300$ GeV and $M=0.3$ GeV, the minimum and secondary maximum occur at 92.92 and 166.86 keV, respectively, for the phenomenological
speed distribution. Throughout the 899 sampled mass pairs within
$200\leq m_\chi/\mathrm{GeV}\leq500$ and
$0.3\leq M/\mathrm{GeV}\leq3$, the minimum remains between 90.42 and
93.22 keV. The non-monotonic structure persists at all these points
in the Standard Halo Model, with minima between 87.25 and 95.95 keV.
Motivated by the high-energy recoil reported by LUX-ZEPLIN (LZ), we
incorporate energy reconstruction using 10,000 NEST-simulated nuclear
recoils. For the reference masses and phenomenological distribution,
the reconstructed yield ratio between 15--200 and 200--270 keV is
16.14. Visible dark-photon bounds and perturbative unitarity identify
alternative mass combinations capable of producing one expected
high-energy recoil under the adopted assumptions.
\end{abstract}

\maketitle

\section{Introduction}

The nature of dark matter and its interaction with ordinary
matter remain central questions in fundamental physics.
Direct detection experiments provide a framework for
investigating these interactions through the nuclear recoil
spectra produced by incident dark matter particles
\cite{Pospelov:2000bq,Sigurdson:2004zp,Masso:2009mu}.

Recently, the LUX-ZEPLIN (LZ) Collaboration \cite{LZ}
reported a nuclear recoil event with a reconstructed
energy of approximately $248\,\mathrm{keV}$.
This observation has motivated several dark matter
interpretations \cite{Khan:2026osp,Khan:2026nwp,Chattaraj:2026hui},
including scenarios involving anapole interactions
\cite{Bera:2026ndp}.
In the present work, we use this event as a reference
for investigating the spectral properties of anapole
dark matter, without assigning it a dark matter origin.

Anapole interactions \cite{zeldovich} are particularly
relevant for Majorana fermions, for which diagonal
electric and magnetic dipole moments are forbidden,
whereas an electromagnetic anapole moment is allowed
\cite{Barger:2010gv,Ho:2012bg,Hambye:2021xvd,Ibarra:2022nzm}.
The resulting scattering amplitude exhibits a
characteristic dependence on the momentum transfer,
the incident velocity, and the electromagnetic
properties of the target nucleus.

We consider a dark-sector model previously introduced
in Refs.~\cite{Arias:2019iwo,Gamboa:2019bmy}, in which
a Majorana fermion couples axially to a massive dark
photon. The interaction with ordinary matter arises
through kinetic mixing between the dark photon and
the electromagnetic field. In the low-momentum limit,
this mechanism generates an effective anapole
interaction, while at finite momentum transfer the
mediator propagator is retained explicitly.

Starting from the relativistic scattering amplitude,
we derive the corresponding nonrelativistic interaction
and evaluate the nuclear charge, orbital, and magnetic
responses of xenon, including their interference.
Their combined momentum dependence gives rise to a
non-monotonic recoil spectrum characterized by a
local minimum and a secondary maximum.

The principal question addressed in this work is
whether these spectral features depend strongly on
the particular choice of dark-sector parameters and
astrophysical assumptions. To this end, we perform
independent and simultaneous variations of the
Majorana fermion and mediator masses. We subsequently
investigate the sensitivity of the spectrum to the
incident speed distribution, comparing a family of
phenomenological distributions with the Standard
Halo Model \cite{Baxter:2021DD}.

This analysis reveals a substantial domain in which
the position of the spectral minimum is comparatively
insensitive to variations of both particle masses and
the adopted velocity distribution. The secondary
maximum, in contrast, retains a stronger dependence
on these parameters. This distinction is relevant
for separating spectral properties associated with
the nuclear responses from those sensitive to the
particle-physics and astrophysical inputs.

The high-energy recoil reported by LZ also provides
a reference for investigating the accompanying
low-energy signal predicted by the model. We examine
energy-reconstruction effects using NEST and
subsequently evaluate the absolute recoil yields
subject to independent dark-photon constraints and
perturbative unitarity. The distinction between
spectral shape and absolute normalization is
essential: the existence of a characteristic
spectral structure does not guarantee an observable
event rate.

The paper is organized as follows. Sections II and
III describe the relativistic interaction and its
nonrelativistic reduction. Section IV presents the
numerical analysis of the recoil spectrum, including
its dependence on both dark-sector masses and the
velocity distribution. Section V examines the
relative spectral strength with respect to the
248 keV reference recoil. Detector-response effects
and absolute recoil yields are discussed in Sections
VI and VII, respectively. Section VIII summarizes
our conclusions.

\section{Anapole interactions and massive dark photons}
\label{sec:anapole}

We consider the model introduced in ~\cite{Arias:2019iwo,Gamboa:2019bmy}, in which anapole interactions emerge from the coupling between a dark fermionic sector and ordinary electromagnetic fields through a massive hidden photon. The dark sector contains a Majorana fermion $\chi$, with mass $m_\chi$, and an Abelian gauge field $G_\mu$, whereas the visible sector contains the electromagnetic field $A_\mu$ and the charged fermions of the Standard Model.

The physical origin of the interaction can be understood from the anapole vertex originally discussed by Zeldovich~\cite{zeldovich}. For a Majorana fermion, the diagonal electromagnetic vector and dipole form factors vanish, while an anapole interaction is allowed.

\begin{figure}[htbp]
\centering
\begin{tikzpicture}[scale=1.0,thick]

\fill (0,0) circle (0.14);

\draw[->] (-1.7,1.1) -- (-0.13,0.08);
\draw[->] (-0.13,-0.08) -- (-1.7,-1.1);

\node at (-1.85,1.25) {$\chi$};
\node at (-1.85,-1.25) {$\bar\chi$};

\draw[decorate,
 decoration={snake,amplitude=2pt,
 segment length=7pt}]
 (0.14,0) -- (2.2,0);

\node at (1.25,0.35) {$\gamma^*$};

\end{tikzpicture}

\caption{Effective Zeldovich anapole vertex. The black circle represents the coupling between Majorana fermions and a virtual photon.}
\label{fig:zeldovich}
\end{figure}
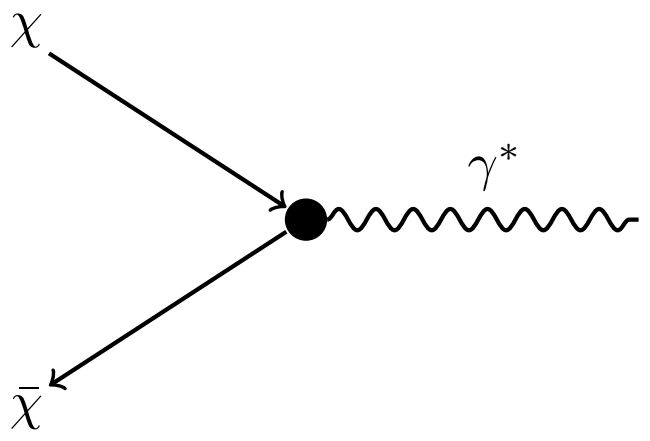

The corresponding effective vertex is represented in Fig.~\ref{fig:zeldovich}. The black circle denotes the effective interaction between the Majorana fermion and a virtual photon.

\begin{figure}[htbp]
\centering
\begin{tikzpicture}[scale=0.95,thick]

\fill (0,0) circle (0.14);

\fill (4,0) circle (0.08);

\draw[->] (-1.5,1.1) -- (-0.12,0.08);
\draw[->] (-0.12,-0.08) -- (-1.5,-1.1);

\node at (-1.65,1.25) {$\chi$};
\node at (-1.65,-1.25) {$\bar\chi$};

\draw[->] (5.5,1.1) -- (4.08,0.08);
\draw[->] (4.08,-0.08) -- (5.5,-1.1);

\node at (5.65,1.25) {$f$};
\node at (5.65,-1.25) {$\bar f$};

\draw[decorate,
 decoration={snake,amplitude=2pt,
 segment length=7pt}]
 (0.14,0) -- (3.92,0);

\node at (2,0.38) {$\gamma^*$};

\end{tikzpicture}

\caption{Effective connection between the dark and visible sectors through a virtual photon. The dark anapole vertex is joined to the electromagnetic vertex of a charged Standard Model fermion.}
\label{fig:pasting}
\end{figure}
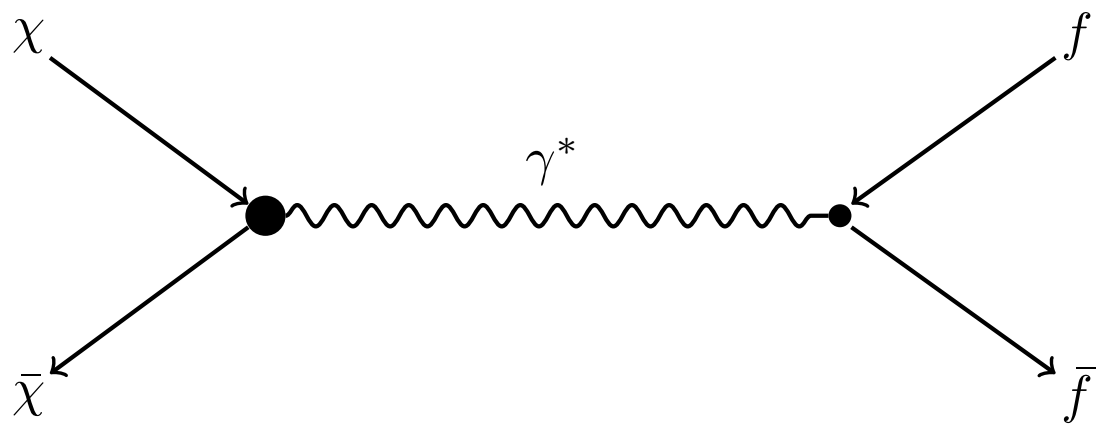

The interaction with ordinary matter follows by connecting the dark-sector vertex to the electromagnetic current of charged  Standard Model fermions. This construction is illustrated in Fig.~\ref{fig:pasting}, where the virtual photon connects the dark and visible sectors.

In the model considered here, this effective interaction is generated by a more fundamental mechanism involving a massive dark photon and kinetic mixing with the ordinary photon.

The relevant Lagrangian is
\begin{eqnarray}
\mathcal L &=&
\frac12\bar\chi(i\slashed{\partial}
-g_\chi\slashed{G}\gamma_5-m_\chi)\chi
-\frac14 G_{\mu\nu}G^{\mu\nu}
+\frac12 M^2G_\mu G^\mu
\nonumber\\
&&+\bar\psi(i\slashed{\partial}
-e\slashed{A}-m_\psi)\psi
-\frac14 F_{\mu\nu}F^{\mu\nu} +\frac{\xi}{2}F_{\mu\nu}G^{\mu\nu}, 
\label{eq:darklagrangian}
\end{eqnarray}
where 
\begin{equation}
F_{\mu\nu}=\partial_\mu A_\nu-\partial_\nu A_\mu,
\qquad
G_{\mu\nu}=\partial_\mu G_\nu-\partial_\nu G_\mu.
\end{equation}
Here $\chi$ denotes a Majorana fermion belonging to the dark sector, while $G_\mu$ is the massive dark photon field. The fields $\psi$ and $A_\mu$ represent, respectively, the charged fermions of the Standard Model and the ordinary electromagnetic gauge field. The parameters $g_\chi$ and $e$ are the corresponding coupling constants, whereas $\xi$ describes the kinetic mixing between the dark and visible photons.

Here $M$ denotes the dark-photon mass, $g_\chi$ is the axial coupling of the Majorana fermion, and $\xi$ parametrizes the kinetic mixing between the visible and hidden gauge fields. The mass $M$ may originate from spontaneous symmetry breaking in the hidden sector or from a Stueckelberg mechanism.

The axial interaction
\begin{equation}
\mathcal L_{\chi G}
=-\frac{g_\chi}{2}
\bar\chi\gamma^\mu\gamma_5\chi G_\mu,
\label{eq:axialdark}
\end{equation}
provides the fundamental dark-sector vertex. The factor $1/2$ is the conventional Majorana bilinear normalization; $g_\chi$ denotes the physical axial vertex coupling in Eq.~(\ref{eq:darkamplitude}).

The connection with ordinary matter involves three elements: the axial coupling of the Majorana fermion to $G_\mu$, the kinetic mixing between $G_\mu$ and $A_\mu$, and the electromagnetic coupling to charged Standard Model fermions.

\begin{figure}[htbp]
\centering
\begin{tikzpicture}[scale=0.95,thick]

\fill (0,0) circle (0.09);

\fill (5,0) circle (0.09);

\draw[->] (-1.4,-1.0) -- (0,0);
\draw[->] (0,0) -- (-1.4,1.0);

\node at (-1.6,-1.12) {$\chi(k)$};
\node at (-1.6,1.12) {$\chi(k')$};

\draw[->] (6.4,-1.0) -- (5,0);
\draw[->] (5,0) -- (6.4,1.0);

\node at (6.65,-1.12) {$f(p)$};
\node at (6.65,1.12) {$f(p')$};

\draw[decorate,
 decoration={snake,amplitude=2pt,
 segment length=7pt}]
 (0.09,0) -- (2.35,0);

\node at (1.15,0.42) {$G_\mu$};

\draw (2.35,-0.22) -- (2.35,0.22);
\draw (2.48,-0.22) -- (2.48,0.22);

\node at (2.42,-0.48) {$\xi$};

\draw[decorate,
 decoration={snake,amplitude=2pt,
 segment length=7pt}]
 (2.48,0) -- (4.91,0);

\node at (3.75,0.42) {$A_\mu$};

\end{tikzpicture}

\caption{Elastic scattering of a Majorana dark fermion with a charged Standard Model fermion through the exchange of a massive dark photon $G_\mu$ and kinetic mixing with the ordinary photon $A_\mu$. The mixing insertion is proportional to $\xi(q^2g_{\mu\nu}-q_\mu q_\nu)$.}
\label{fig:massivedark}
\end{figure}
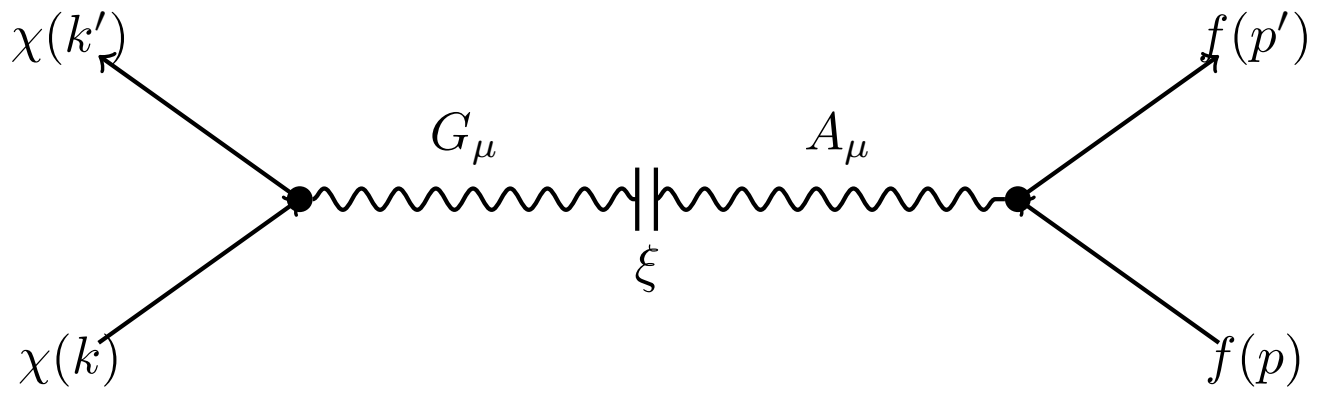

The corresponding diagram is shown in Fig.~\ref{fig:massivedark}.
Unlike the effective diagrams discussed above, this diagram explicitly displays the massive dark-photon propagator and the kinetic-mixing insertion.

An important feature of this model is that the dark-photon mass is retained explicitly. The kinetic mixing introduces the momentum-dependent tensor structure
\begin{equation}
i\xi(q^2g_{\mu\nu}-q_\mu q_\nu),
\label{eq:mixingvertex}
\end{equation}
where $q^\mu$ denotes the four-momentum transferred between the dark and visible
sectors.

Combining this mixing insertion with the massive dark-photon propagator gives, to first order in $\xi$, the effective anapole vertex
\begin{equation}
\Gamma^\mu_{\chi\gamma}(q)
=
g_\chi\xi
\frac{
q^2\gamma^\mu-q^\mu\slashed q
}{
M^2-q^2
}\gamma_5 ,
\label{eq:effectiveanapole}
\end{equation}
up to the overall vertex convention.

This expression satisfies
\begin{equation}
q_\mu\Gamma^\mu_{\chi\gamma}(q)=0,
\end{equation}
as required by electromagnetic gauge
invariance.

In the low-momentum regime, $|q^2|\ll M^2$, the vertex reduces to
\begin{equation}
\Gamma^\mu_{\chi\gamma}(q)
\simeq
\frac{g_\chi\xi}{M^2}
(q^2\gamma^\mu-q^\mu\slashed q)\gamma_5 .
\end{equation}

This is the structure of the conventional anapole interaction,
\begin{equation}
\mathcal L_{\mathrm{anapole}}
\propto
\frac{g_\chi\xi}{M^2}
\bar\chi\gamma^\mu\gamma_5\chi
\,\partial^\nu F_{\mu\nu},
\end{equation}
recovering the effective description discussed in Ref.~\cite{Arias:2019iwo,Gamboa:2019bmy}.

Thus, the conventional anapole coupling emerges as the low-momentum limit of a theory containing a massive dark photon.

For the present analysis, however, we retain the full dependence on $M^2-q^2$. The corresponding elastic scattering amplitude for $\chi f\to\chi f$, where $f$ is a charged Standard Model fermion, can be written as
\begin{align}
\mathcal M={}&
\frac{eQ_f g_\chi\xi}{M^2-q^2}
\left[
\bar u_\chi(k')
\gamma^\mu\gamma_5u_\chi(k)
\right]
\nonumber\\
&\times
\left[
\bar u_f(p')\gamma_\mu u_f(p)
\right],
\label{eq:darkamplitude}
\end{align}
up to an overall sign, after using electromagnetic current conservation. Here $Q_f$ denotes the electric charge of $f$ in units of $e$.

For elastic scattering in the non-relativistic regime, the momentum transfer is predominantly spacelike,
\begin{equation}
q^2\simeq-|\mathbf q|^2,
\qquad
M^2-q^2\simeq M^2+|\mathbf q|^2.
\end{equation}

Consequently, the dark-photon mass introduces a nontrivial momentum dependence into the scattering amplitude.

For nuclear scattering, the electromagnetic fermion current must be replaced by the corresponding nuclear electromagnetic current, including its charge and magnetic form factors.

The momentum transfer is related to the nuclear recoil energy through
\begin{equation}
|\mathbf q|^2=2m_AE_R,
\end{equation}
where $m_A$ is the nuclear mass and
$E_R$ is the recoil energy.

In the following section, we perform the non-relativistic reduction of this amplitude and identify the operators governing the nuclear response, which provide the starting point for calculating the differential recoil rate in xenon detectors.

\section{Non-relativistic reduction and nuclear interactions}
\label{sec:nonrelativistic}

We now consider the non-relativistic limit of the scattering amplitude obtained in the previous section.
This approximation is appropriate for direct dark matter detection, where the velocities of the incident dark fermions are much smaller than the speed of light.

For scattering from xenon, the electromagnetic current must be expressed in terms of nucleonic degrees of freedom. The corresponding electromagnetic vertex is
\begin{equation}
\Gamma_N^\mu(q)=
F_1^N(q^2)\gamma^\mu+
\frac{iF_2^N(q^2)}{2m_N}
\sigma^{\mu\nu}q_\nu,
\qquad
G_M^N=F_1^N+F_2^N .
\label{eq:nucleonvertex}
\end{equation}

Here $F_1^N$ and $F_2^N$ are the Dirac and Pauli form factors, respectively, and $G_M^N$ is the magnetic form factor. The index $N$ denotes a proton or neutron.

We use the metric $g^{\mu\nu}=
\mathrm{diag}(1,-1,-1,-1)$ and define
\begin{equation}
\sigma^{\mu\nu}
=\frac{i}{2}[\gamma^\mu,\gamma^\nu],
\qquad
q=k'-k=p-p',
\end{equation}
where $p,p'$ refer to the dark fermion and $k,k'$ to the nucleon. Throughout the non-relativistic analysis,
$q^2$ denotes the squared three-momentum
transfer, $|\mathbf{q}|^2$.

The non-relativistic expansion is performed using spinors normalized by $\bar u u=2m$ and spin operators $\mathbf S=\boldsymbol{\sigma}/2$. To leading relevant order, the axial current of the Majorana fermion becomes
\begin{eqnarray}
\bar u_\chi(p')\gamma^0\gamma_5u_\chi(p)
&=&4m_\chi\,
\mathbf S_\chi\cdot\mathbf V_\chi+\cdots,
\\
\bar u_\chi(p')\boldsymbol{\gamma}\gamma_5u_\chi(p)
&=&4m_\chi\,\mathbf S_\chi+\cdots,
\end{eqnarray}
where
\begin{equation}
\mathbf V_\chi=\frac{\mathbf p+\mathbf p'}{2m_\chi}.
\end{equation}

The electromagnetic nucleon current contains both convection and magnetization contributions. Its leading components are
\begin{eqnarray}
J_N^0&=&2m_NF_1^N+\cdots,
\\
\mathbf J_N&=&
2m_NF_1^N\mathbf V_N
+iG_M^N\boldsymbol{\sigma}_N
\times\mathbf q+\cdots,
\end{eqnarray}
with
\begin{equation}
\mathbf V_N=\frac{\mathbf k+\mathbf k'}{2m_N}.
\end{equation}

The contraction of the axial dark current with the electromagnetic nucleon current gives
\begin{equation}
A_\chi^\mu J_{N\mu}
=8m_\chi m_NF_1^N
\mathbf S_\chi\cdot
(\mathbf V_\chi-\mathbf V_N)
-8im_\chi G_M^N
\mathbf S_\chi\cdot
(\mathbf S_N\times\mathbf q).
\label{eq:currentcontraction}
\end{equation}

This result shows that the interaction contains two distinct contributions. The first originates from the nucleon charge and convection current, while the second is associated with the nucleon magnetization. Both are consequences of the same relativistic anapole interaction.

For elastic scattering, we introduce the transverse relative velocity
\begin{equation}
\mathbf v^\perp=
\mathbf V_\chi-\mathbf V_N
=\mathbf v-\frac{\mathbf q}{2\mu_{\chi N}},
\qquad
\mathbf v^\perp\cdot\mathbf q=0,
\end{equation}
where $\mu_{\chi N}$ is the reduced mass of the dark fermion--nucleon system.

The interaction can then be expressed in terms of the standard non-relativistic operators \cite{Fitzpatrick:2012ix,Anand:2013yka},
which LZ has also used to constrain WIMP--nucleon couplings in an extended energy region \cite{LZ:2023lvz}
\begin{equation}
\mathcal O_8=
\mathbf S_\chi\cdot\mathbf v^\perp,
\qquad
\mathcal O_9=
i\mathbf S_\chi\cdot
\left(\mathbf S_N\times
\frac{\mathbf q}{m_N}\right).
\label{eq:NRoperators}
\end{equation}

The resulting non-relativistic amplitude is
\begin{equation}
\mathcal M_{\mathrm{NR}}
=4m_\chi m_N
\left[
c_8^N(\mathbf q^2)\mathcal O_8+
c_9^N(\mathbf q^2)\mathcal O_9
\right],
\label{eq:NRamplitude}
\end{equation}
where
\begin{equation}
c_8^N(\mathbf q^2)=
\frac{2eg_\chi\xi F_1^N}
{M^2+\mathbf q^2},
\qquad
c_9^N(\mathbf q^2)=
-\frac{2eg_\chi\xi G_M^N}
{M^2+\mathbf q^2}.
\label{eq:NRcoefficients}
\end{equation}

The relative minus sign follows from our convention for the momentum transfer. When the momentum-transfer convention is reversed, $\mathcal O_9$ changes sign and its coefficient must also change sign to preserve the physical amplitude. In particular, when using the nuclear responses of Ref.~\cite{Anand:2013yka}, for which $\mathbf q_{\rm AFH}=-\mathbf q$, the coefficient of $\mathcal O_9$ has the opposite sign to that in Eq.~\eqref{eq:NRcoefficients}, while the coefficient of $\mathcal O_8$ is unchanged.

It is important to notice that the two operators are not independent interactions; their coefficients are determined by the same underlying coupling constants and share the massive dark-photon propagator.

Consequently, the nuclear recoil spectrum receives
contributions from the charge, orbital, and magnetic
responses, as well as their interference.
The importance of nuclear response functions in
anapole dark matter scattering has been previously
emphasized in Ref.~\cite{Gresham}.
The interference contribution is particularly
important because it can produce destructive
interference and modify the energy dependence
of the differential recoil rate.

In the following section, we incorporate these operators into the nuclear response functions of xenon and evaluate their contributions to the recoil spectrum.

\section{Numerical predictions and spectral extrema}

The nuclear recoil spectrum follows from the nonrelativistic
interaction derived above, the isotope-dependent xenon responses,
and the incident dark matter velocity distribution. The differential
recoil rate per unit detector mass is
\begin{equation}
\frac{dR}{dE_R}=
\frac{\rho_\chi}{m_\chi m_A}
\int_{v\geq v_{\min}(E_R)}d^3v\,
f_{\rm lab}(\mathbf v)\,v\,\frac{d\sigma_A}{dE_R},
\end{equation}
where $\rho_\chi$ is the local dark matter density, $m_A$ is the
nuclear mass, and $f_{\rm lab}(\mathbf v)$ is the normalized
detector-frame velocity density. The cross section is determined by
the operators $O_8$ and $O_9$ and their nuclear responses.
For elastic scattering, in units with $c=1$,
\begin{equation}
v_{\min}(E_R)=\sqrt{\frac{m_A E_R}{2\mu_{\chi A}^2}},\qquad
\mu_{\chi A}=\frac{m_\chi m_A}{m_\chi+m_A}.
\end{equation}

We introduce a family of normalized trial speed densities
\begin{equation}
f(x)=N x^n e^{-b x^2},\qquad n=2k+2,
\label{27}
\end{equation}
where $x=v/v_0$, $b>0$, and $v_0$ is a speed scale. The case
$k=0$ recovers the untruncated Maxwell--Boltzmann speed density.
The parameter $k$ provides a phenomenological way to explore
departures from this speed distribution.
Normalization gives
\begin{equation}
\int_0^\infty f(x)\,dx=1,\qquad
N=\frac{2b^{(n+1)/2}}{\Gamma((n+1)/2)}.
\end{equation}
The mode and the parameter $b$ are related by
\begin{equation}
x_{\rm modal}=\sqrt{\frac{n}{2b}},\qquad
b=\frac{n v_0^2}{2v_{\rm modal}^2}.
\end{equation}
For the isotropic trial distribution in the detector frame,
\begin{equation}
f_{\rm lab}(\mathbf v)=\frac{f(v/v_0)}{4\pi v_0 v^2}.
\end{equation}
The angle-integrated recoil rate becomes
\begin{equation}
\frac{dR}{dE_R}=
\frac{\rho_\chi}{m_\chi m_A}
\int_{v_{\min}(E_R)}^\infty dv\,\frac{f(v/v_0)}{v_0}\,
v\,\frac{d\sigma_A}{dE_R}.
\end{equation}

The nuclear responses are reconstructed directly from the GCN xenon density matrices distributed with \texttt{dmscatter}~\cite{Gorton:2022}.
Our reference parameters are
\begin{equation}
m_\chi=300\,\mathrm{GeV},\quad M=0.3\,\mathrm{GeV},\quad k=2,
\end{equation}
with $n=6$ and $v_{\rm modal}=500\,\mathrm{km\,s^{-1}}$.
This untruncated trial distribution is adopted as a phenomenological
benchmark for the high-recoil-energy region; it is not identified with
an equilibrium Galactic halo model. Its astrophysical sensitivity is
examined in Sec.~\ref{sec:velocity_dependence}.
A finite upper incident speed $v_{\max}$ imposes the kinematic bound
\begin{equation}
E_R^{\rm max}=\frac{2\mu_{\chi A}^2}{m_A}v_{\max}^2,
\end{equation}
where $v_{\max}$ is expressed in units of $c$.

\subsection{Isotope-resolved recoil spectrum}

We use the momentum-transfer convention of Ref.~\cite{Anand:2013yka} when constructing the nuclear responses: $\mathbf q_{\rm AFH}=-\mathbf q$, with $\mathbf q$ defined in Sec.~III. Thus the coefficient of $\mathcal O_9$ in that convention is $+2eg_\chi\xi G_M^N/(M^2+\mathbf q^2)$; the coefficient of $\mathcal O_8$ is unchanged. This conversion is essential for the mixed response.

Let $F=(F_1^p,F_1^n)^T$, $G=(G_M^p,G_M^n)^T$ and $C(q)=eg_\chi\xi/(M^2+\mathbf q^2)$. We define
\begin{equation}
 W_{\Delta\Sigma',A}^{NN'}(q)=
 \sum_J\langle J_A\|\Delta_J^N\|J_A\rangle
 \langle J_A\|\Sigma_J^{\prime N'}\|J_A\rangle ,
 \label{eq:mixed_order}
\end{equation}
where the first index belongs to the orbital operator and the second to the transverse spin operator (real reduced matrix elements in the adopted convention). In the native \texttt{dmscatter} mixed-response array the order is instead $\Sigma',\Delta$; it must be transposed before contracting $F$ on the left and $G$ on the right. The mixed matrix is not assumed symmetric.

For spin-$1/2$ dark matter, the response kernel is
\begin{align}
 \mathcal K_A &=
  v_{\perp A}^2 F^T W_{M,A}F
 +\frac{\mathbf q^2}{m_N^2}
 \left[F^T W_{\Delta,A}F
 +\frac14G^T W_{\Sigma',A}G
 -F^T W_{\Delta\Sigma',A}G\right],
 \label{eq:corrected_kernel}
\end{align}
where $v_{\perp A}^2=v^2-v_{\min}^2$ in units with $c=1$. The minus sign and ordered proton--neutron contraction in the last term are both required. The cross section and isotope-averaged rate are
\begin{align}
 \frac{d\sigma_A}{dE_R}&=\frac{m_A}{2\pi v^2}
 \frac{4\pi}{2J_A+1}C(q)^2\mathcal K_A,\\
 r_{\rm Xe}(E_R)&=\sum_A x_A\frac{dR_A}{dE_R},
 \label{eq:isotope_average}
\end{align}
where $x_A=a_A m_A/\sum_B a_B m_B$ for number abundances $a_A$. The seven included GCN xenon isotopes are $A=128,129,130,131,132,134,136$, with $J_{129}=1/2$, $J_{131}=3/2$ and zero spin for the others. Detailed nuclear structure calculations for the
spin-dependent responses of the xenon isotopes
$^{129}\mathrm{Xe}$ and $^{131}\mathrm{Xe}$,
including chiral effective field theory currents,
can be found in Ref.~\cite{Klos}.

For the numerical form factors, with $Q^2=\mathbf q^2$, we use $\tau=Q^2/(4m_N^2)$ and the dipole and Galster parametrizations \cite{Galster}
\begin{align}
 G_D&=(1+Q^2/(0.71\,\mathrm{GeV}^2))^{-2},\\
 G_E^p&=G_D,\qquad G_E^n=-\frac{\mu_n\tau G_D}{1+5.6\tau},\\
 G_M^N&=\mu_N G_D,\qquad F_1^N=\frac{G_E^N+\tau G_M^N}{1+\tau},
\end{align}
where $\mu_p=2.7928473$, $\mu_n=-1.9130427$ and $m_N=0.938272\,\mathrm{GeV}$.

We reconstruct the charge, orbital, transverse-spin and ordered mixed responses directly in the proton--neutron basis using the original one-body densities and harmonic-oscillator radial integrals. In the zero-momentum limit we recover $4\pi W_M^{pp}(0)/(2J_A+1)=Z^2$ and its neutron analogue, as well as the angular-momentum identity obtained by combining the transverse orbital and spin multipoles. The transverse amplitude squared is nonnegative for each isotope. Increasing the radial integration order from 160 to 240 Gauss--Legendre points leaves the numerical responses unchanged to within $10^{-10}$ of each component's maximum magnitude. No adjustment to the nuclear densities or particle parameters is made.

The response functions are evaluated over $10\leq E_R\leq270$ keV with a recoil-energy spacing of 0.1 keV, evaluating the nuclear matrices directly at each recoil momentum. For the reference parameters we find
\begin{equation}
E_{\min}\simeq92.92\,\mathrm{keV},\qquad E_{\max}\simeq166.86\,\mathrm{keV}.
\label{eq:spectralextrema}
\end{equation}
The extrema are located by cubic-spline interpolation on the numerical grid; the quoted digits do not represent a physical uncertainty.

\begin{table}[htbp]
\centering
\caption{Isotope-averaged rate decomposition at the reference local minimum at 92.92 keV. Rates are in common relative units.}
\label{tab:minimum}
\begin{tabular}{lc}\toprule Contribution & Rate ($10^{-6}$)\\\midrule
Charge & 0.08587\\
Orbital & 0.00890\\
Magnetic & 1.45531\\
Interference & -0.19641\\
Total & 1.35366\\\bottomrule
\end{tabular}
\end{table}

\begin{figure}[htbp]
\centering
\IfFileExists{spectrum_corrected_framed.png}{%
  \includegraphics[draft=false,width=0.85\textwidth]{spectrum_corrected_framed.png}%
}{%
  \includegraphics[draft=false,width=0.85\textwidth]{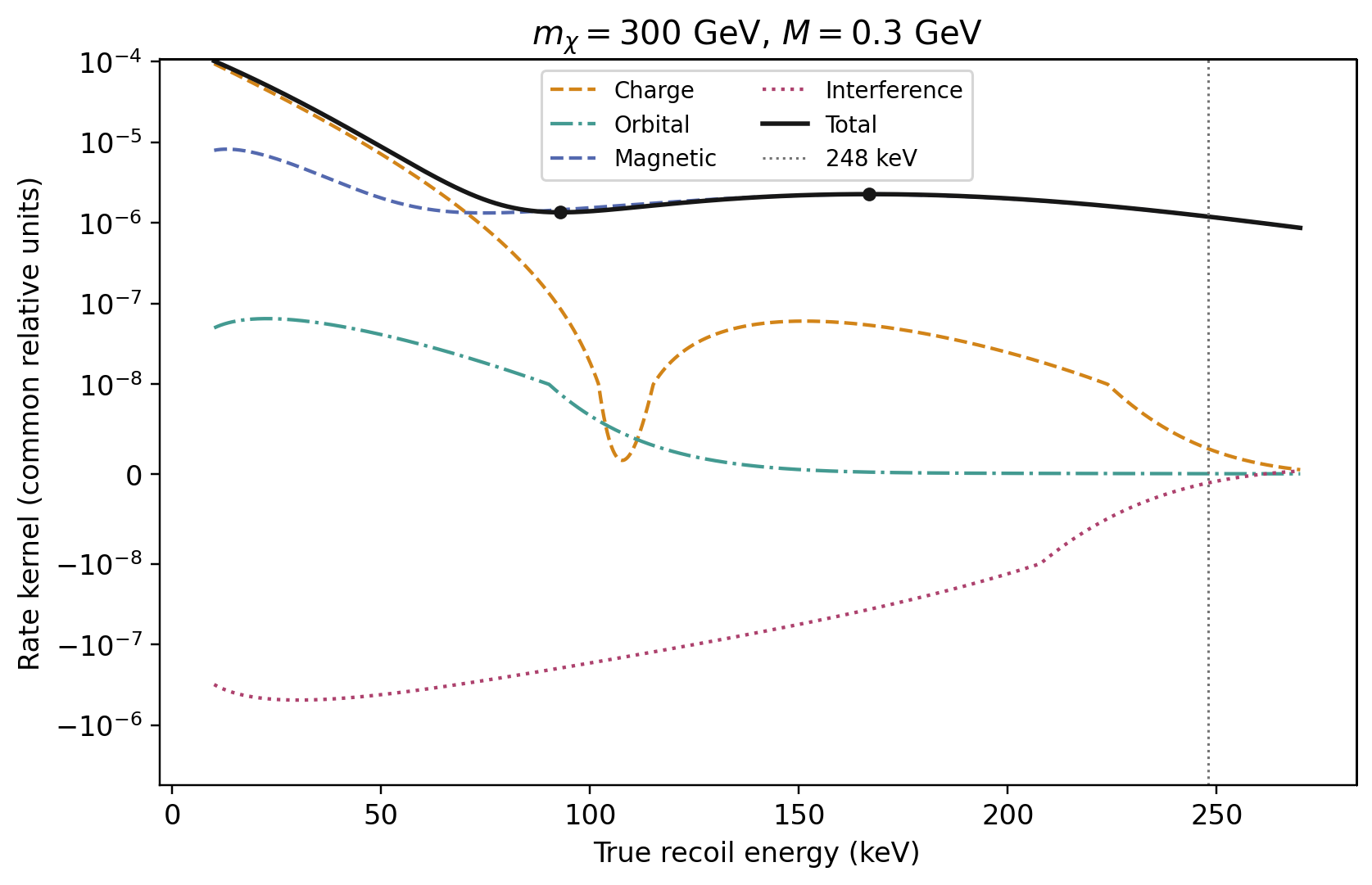}%
}
\caption{Isotope-averaged xenon recoil spectrum and its four contributions for $m_\chi=300$ GeV, $M=0.3$ GeV and $k=2$, with $v_{\rm modal}=500\,\mathrm{km\,s^{-1}}$. The symmetric logarithmic scale accommodates signed interference. The filled circles indicate the principal extrema.}
\label{fig:spectrum}
\end{figure}

Figure~\ref{fig:spectrum} shows the isotope-averaged
xenon recoil spectrum together with its charge, orbital,
magnetic, and interference contributions. The two filled
circles indicate the local minimum and the secondary maximum
given in Eq.~(\ref{eq:spectralextrema}).

The interference is negative near the minimum, where the magnetic response dominates. The fractional rise to the secondary maximum is $67.98\%$. Destructive orbital--spin interference enhances the non-monotonic structure, but the extrema are determined by the combined recoil dependence of all four responses and the velocity moments.

\subsection{Sensitivity to the Majorana fermion mass}
\label{sec:mass_dependence}

We vary the Majorana fermion mass over
\begin{equation}
20\,\mathrm{GeV}\leq m_\chi\leq500\,\mathrm{GeV},
\label{eq:mass_scan_interval}
\end{equation}
keeping $M=0.3\,\mathrm{GeV}$ and the reference speed distribution
fixed. As $m_\chi$ decreases, the reduced mass decreases and a
larger incident speed is required at a given recoil energy.
This leads to a stronger suppression of high-energy recoils.
For comparison independently of the overall rate, we define
\begin{equation}
\mathcal P(E_R;m_\chi)=
\frac{\displaystyle\frac{dR_\chi}{dE_R}(E_R;m_\chi)}
{\displaystyle\int_{10\,\mathrm{keV}}^{270\,\mathrm{keV}}
 dE_R'\,\frac{dR_\chi}{dE_R'}(E_R';m_\chi)}.
\label{eq:normalized_mass_spectrum}
\end{equation}

\begin{figure}[!htbp]
\centering
\IfFileExists{Figure5_framed.png}{%
  \includegraphics[draft=false,width=0.95\columnwidth]{Figure5_framed.png}%
}{%
  \includegraphics[draft=false,width=0.95\columnwidth]{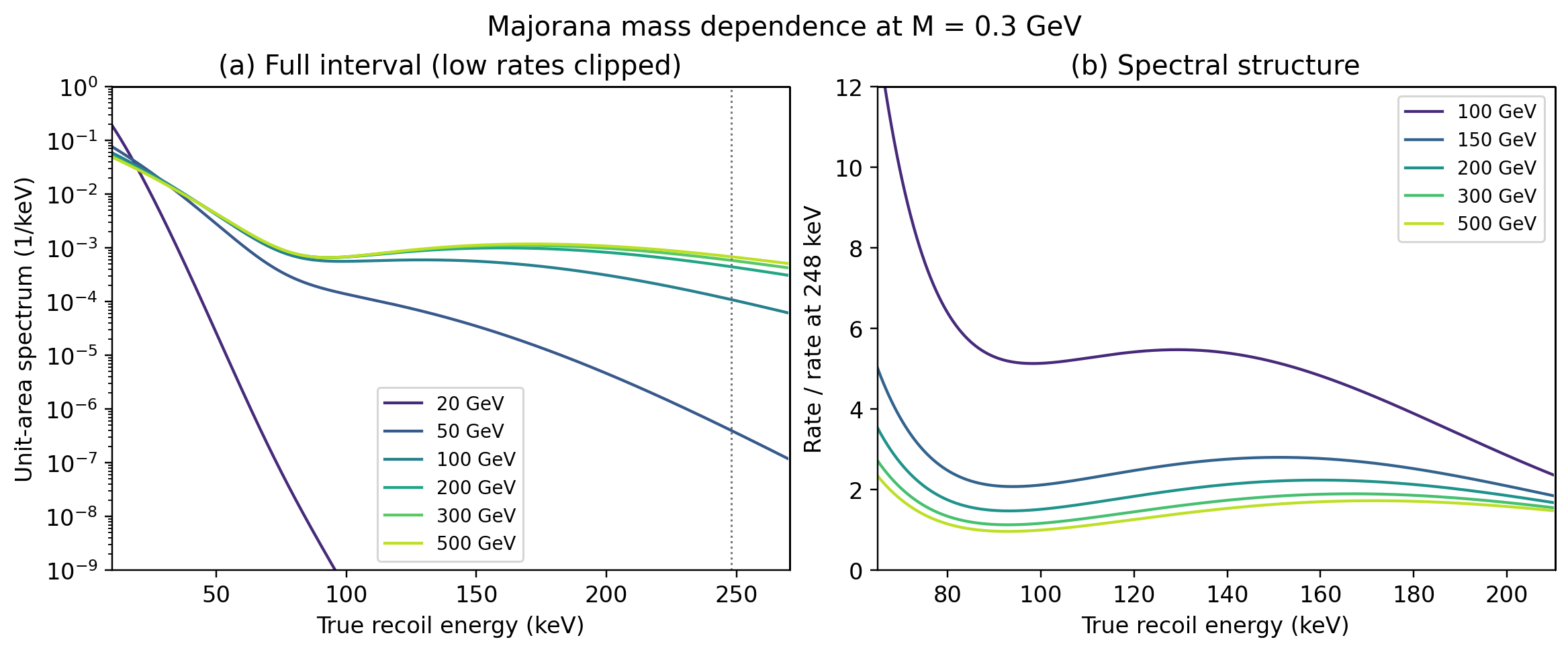}%
}
\caption{Dependence of the true recoil spectrum on the Majorana
mass at $M=0.3\,\mathrm{GeV}$. Panel (a): unit-area spectra over
10--270 keV (very small rates lie outside the displayed scale);
panel (b): spectral structure normalized to the rate at 248 keV.}
\label{fig:mass_sensitivity_spectra}
\end{figure}

Figure~\ref{fig:mass_sensitivity_spectra} shows that the non-monotonic
structure becomes more pronounced as the Majorana mass increases.
Between 200 and 500 GeV, the local minimum remains close to 93 keV,
whereas the secondary maximum shifts from approximately 159.7 to
171.4 keV. For all scans below, we select the minimum--maximum pair
with the largest fractional rise, requiring a rise of at least $1\%$
and an energy separation of at least $5\,\mathrm{keV}$. At fixed $M=0.3\,\mathrm{GeV}$, the first sampled mass satisfying these criteria is $m_\chi=90\,\mathrm{GeV}$; this is not a sharp physical threshold.

\begin{figure}[!htbp]
\centering
\IfFileExists{Figure7_framed.png}{%
  \includegraphics[draft=false,width=0.95\columnwidth]{Figure7_framed.png}%
}{%
  \includegraphics[draft=false,width=0.95\columnwidth]{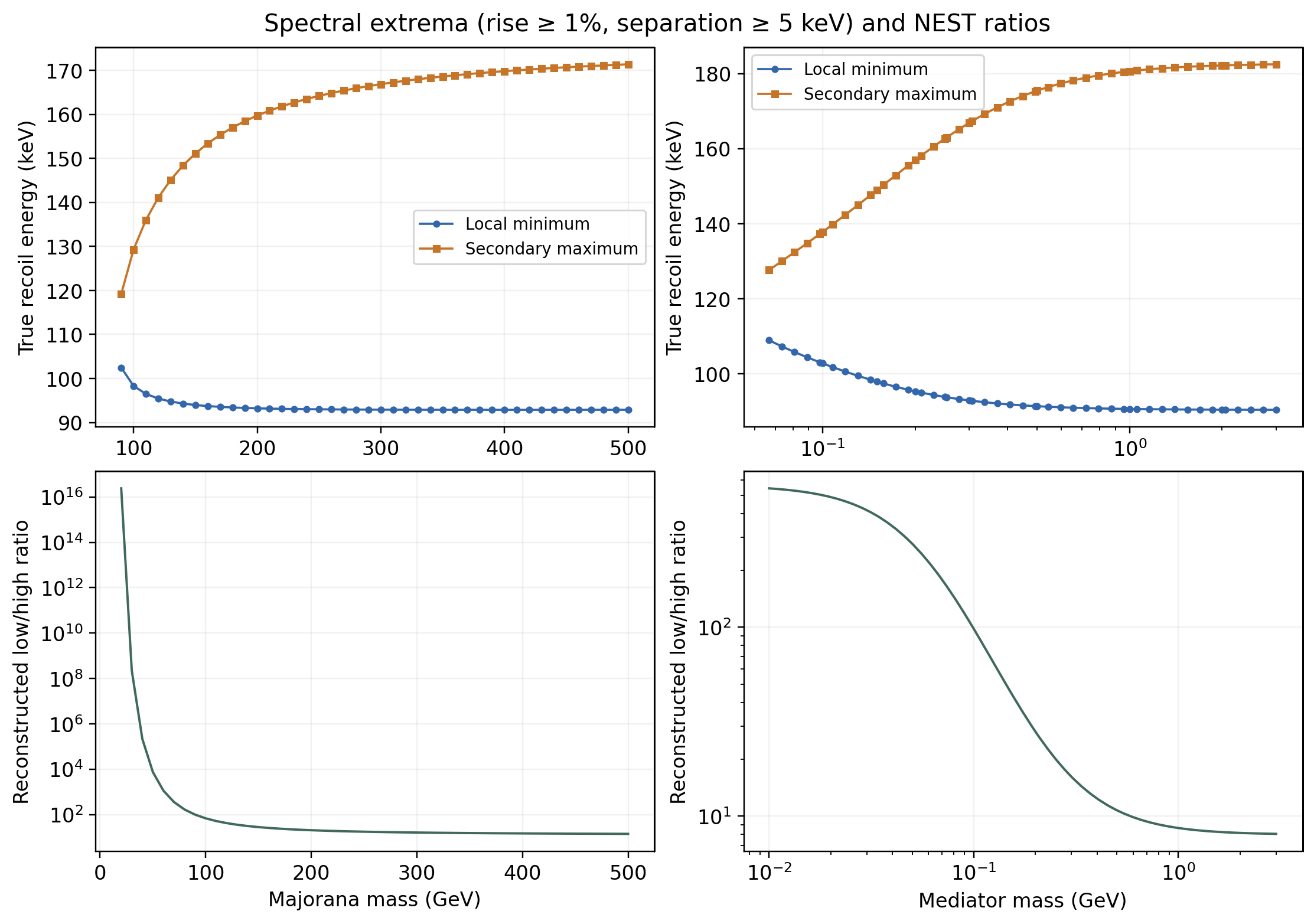}%
}
\caption{Principal extrema (upper panels) and reconstructed low-to-high energy ratios (lower panels). Left: varying $m_\chi$ at fixed $M=0.3$ GeV. Right: varying $M$ at fixed $m_\chi=300$ GeV. Extrema are shown where the numerical rise and separation criteria are satisfied.}
\label{fig:mass_sensitivity_extrema}
\end{figure}

The mass dependence is also reflected in the reconstructed yield ratio
\begin{equation}
\mathcal Q(m_\chi)=
\frac{N_{[15,200]}(m_\chi)}{N_{[200,270]}(m_\chi)},
\label{eq:mass_dependent_ratio}
\end{equation}
with the yields calculated using the detector response described in
Sec.~\ref{sec:detector_response}. At fixed $M=0.3\,\mathrm{GeV}$,
Fig.~\ref{fig:mass_sensitivity_extrema} shows that $\mathcal Q$
decreases from 16.14 at $m_\chi=300\,\mathrm{GeV}$ to 14.11 at
$m_\chi=500\,\mathrm{GeV}$.

For a recoil of 248 keV in $^{131}\mathrm{Xe}$, the minimum incident
speed is approximately $2146\,\mathrm{km\,s^{-1}}$ for
$m_\chi=20\,\mathrm{GeV}$, compared with $425\,\mathrm{km\,s^{-1}}$
for $m_\chi=300\,\mathrm{GeV}$. Thus, predictions in the high-energy
region for the lightest masses are especially sensitive to the
high-speed tail and its physical cutoff.

\subsection{Mediator mass dependence and approximate spectral universality}
\label{sec:universality}

\begin{figure}[!htbp]
\centering
\IfFileExists{Figure6_framed.png}{%
  \includegraphics[draft=false,width=0.95\columnwidth]{Figure6_framed.png}%
}{%
  \includegraphics[draft=false,width=0.95\columnwidth]{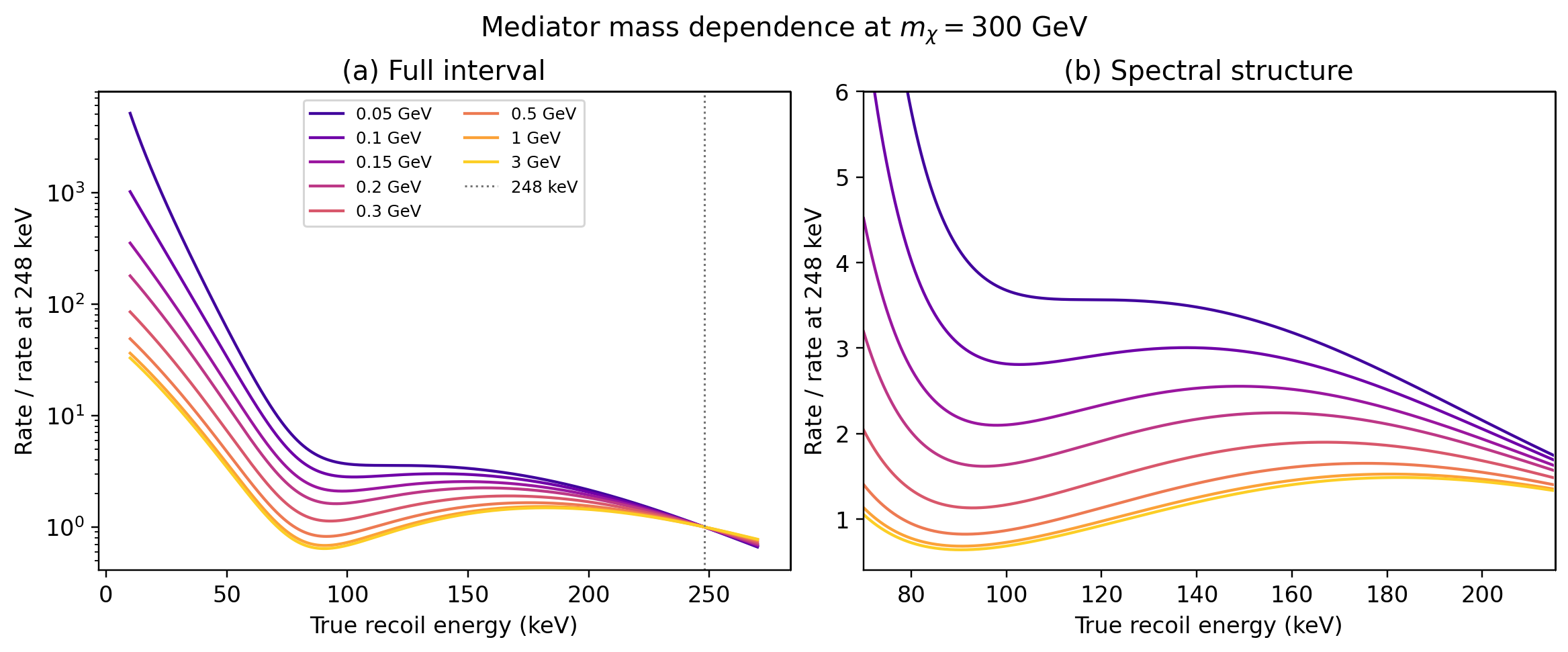}%
}
\caption{Mediator mass dependence of the true recoil spectrum at $m_\chi=300$ GeV. All rates are normalized to the rate at 248 keV. The right panel enlarges the region containing the principal extrema.}
\label{fig:mediator_sensitivity}
\end{figure}

We now vary the mediator mass independently over $0.01\leq M\leq3$ GeV. At $m_\chi=300$ GeV, increasing $M$ from 0.3 to 3 GeV changes the local minimum from 92.92 to 90.42 keV and the secondary maximum from 166.86 to 182.45 keV. For sufficiently light mediators the propagator suppresses the non-monotonic structure. Figure~\ref{fig:mediator_sensitivity} illustrates this behavior.

We next vary both masses simultaneously. We evaluate 49 Majorana masses, in steps of 10 GeV, and 70 mediator masses on an augmented logarithmic grid, giving 3430 mass pairs. In the sampled domain
\begin{equation}
200\leq m_\chi/\mathrm{GeV}\leq500,\qquad
0.3\leq M/\mathrm{GeV}\leq3,
\label{eq:universal_domain}
\end{equation}
all 899 sampled points exhibit a principal minimum--maximum structure according to the criteria above. Their extrema lie within
\begin{align}
90.42\lesssim E_{\min}/\mathrm{keV}\lesssim93.22,\\
159.73\lesssim E_{\max}/\mathrm{keV}\lesssim187.60.
\label{eq:universal_bands}
\end{align}
The minimum remains within a narrow energy band over the sampled mass plane. We refer to this stability as approximate universality; it does not imply invariance of the complete spectrum or exact constancy between sampled points.

The tendency toward a common normalized spectrum can be understood from two distinct limits. For each isotope,
\begin{equation}
\mu_{\chi A}=m_A\left[1-\frac{m_A}{m_\chi}
+\mathcal O\!\left(\frac{m_A^2}{m_\chi^2}\right)\right],
\end{equation}
so the minimum velocity and the shape of the velocity integrals approach mass-independent functions as $m_\chi/m_A\to\infty$. The remaining leading density factor $\rho_\chi/m_\chi$ cancels in the normalized spectrum. Independently, the propagator common to both nonrelativistic coefficients implies
\begin{equation}
\frac{1}{(M^2+\mathbf q^2)^2}
=\frac{1}{M^4}\left[1-\frac{2\mathbf q^2}{M^2}
+\mathcal O\!\left(\frac{\mathbf q^4}{M^4}\right)\right].
\label{eq:heavy_mediator_shape}
\end{equation}
When $M\gg|\mathbf q|$, the leading mediator dependence reduces to an overall factor and cancels in the normalized spectrum. In these joint heavy-particle limits, the shape is governed predominantly by the nuclear responses and the prescribed velocity distribution. Neither limit is imposed in the numerical calculation; the reduced mass and propagator are retained at finite masses.

\subsection{Dependence on the dark matter velocity distribution}
\label{sec:velocity_dependence}

We now test the dependence on the incident speed distribution, first
at the reference masses and then over the full mass plane. The nuclear
responses and particle-physics interaction are unchanged.

For the family of distributions introduced above, with $k=2$, the
normalized speed density in physical units is
\begin{equation}
 p(v)=\frac{2a^{7/2}}{\Gamma(7/2)}v^6e^{-av^2},
 \qquad a=\frac{3}{v_{\rm modal}^2}.
 \label{eq:trial_speed_density}
\end{equation}
We sample the interval
$200\leq v_{\rm modal}/(\mathrm{km\,s^{-1}})\leq600$
in steps of $1\,\mathrm{km\,s^{-1}}$. The principal
minimum--maximum structure satisfies the numerical criteria
defined in Sec.~\ref{sec:mass_dependence} for modal speeds above approximately
$297.4\,\mathrm{km\,s^{-1}}$ within the sampled interval.
This value is an operational threshold for identifying the spectral
structure for the adopted distribution and reference masses, rather
than a kinematic threshold for scattering.

For modal speeds between 350 and $600\,\mathrm{km\,s^{-1}}$, the
positions of the principal extrema obtained on the sampled grid are
\begin{equation}
\begin{split}
 90.21 &\lesssim E_{\min}/\mathrm{keV}\lesssim95.42,\\
 140.81 &\lesssim E_{\max}/\mathrm{keV}\lesssim172.29.
\end{split}
\end{equation}
The modal speed should not be confused with the minimum incident
speed required to produce a recoil of a specified energy. For
$^{131}\mathrm{Xe}$ and $m_\chi=300\,\mathrm{GeV}$, the elastic
scattering kinematics gives minimum incident speeds of 260, 349,
and $425\,\mathrm{km\,s^{-1}}$ for recoil energies of 92.92, 166.86,
and $248\,\mathrm{keV}$, respectively.
These speeds are kinematically accessible within the Galactic halo,
even when the most probable speed is substantially lower than
$500\,\mathrm{km\,s^{-1}}$.

The dependence of anapole dark matter scattering
on the incident velocity distribution has been
previously discussed in Ref.~\cite{Paolo}.
To assess the sensitivity of the spectral extrema
to a conventional astrophysical distribution,
we adopt the truncated Maxwellian of the SHM,
\begin{equation}
 f_{\rm G}(\mathbf u)=
 \frac{e^{-u^2/v_h^2}}{\pi^{3/2}v_h^3\mathcal N_{\rm esc}}
 \Theta(v_{\rm esc}-u),
\end{equation}
where
\begin{equation}
 \mathcal N_{\rm esc}=\operatorname{erf}(z)
 -\frac{2z}{\sqrt{\pi}}e^{-z^2},
 \qquad z=\frac{v_{\rm esc}}{v_h}.
\end{equation}
We take $v_h=238\,\mathrm{km\,s^{-1}}$ and
$v_{\rm esc}=544\,\mathrm{km\,s^{-1}}$, following the
conventions of Ref.~\cite{Baxter:2021DD}. The velocity distribution
in the detector frame is obtained from
\begin{equation}
 f_{\rm lab}(\mathbf v)=
 f_{\rm G}(\mathbf v+\mathbf v_d),
\end{equation}
with a representative detector speed
$v_d=|\mathbf v_d|=250\,\mathrm{km\,s^{-1}}$ relative to the
Galactic rest frame. The corresponding normalized speed density,
\begin{equation}
 p_{\rm SHM}(v)=v^2\int d\Omega\,f_{\rm lab}(\mathbf v),
\end{equation}
has a maximum near $334\,\mathrm{km\,s^{-1}}$.

For either distribution, the velocity integration of the
isotope-resolved anapole rate involves the two moments
\begin{equation}
\begin{split}
 \eta(v_{\min})&=\int_{v_{\min}}^\infty
 \frac{p(v)}{v}\,dv,\\
 h(v_{\min})&=\int_{v_{\min}}^\infty v p(v)\,dv.
\end{split}
\end{equation}
For speeds expressed in physical units, the charge response is
weighted by $(h-v_{\min}^2\eta)/c^2$, while the orbital, magnetic,
and mixed responses are weighted by $\eta$, up to their common
conversion and kinematic factors. For the SHM, the integration
effectively terminates at $v_{\rm esc}+v_d$.

\begin{figure}[!htbp]
 \centering
 \includegraphics[draft=false,width=\linewidth]{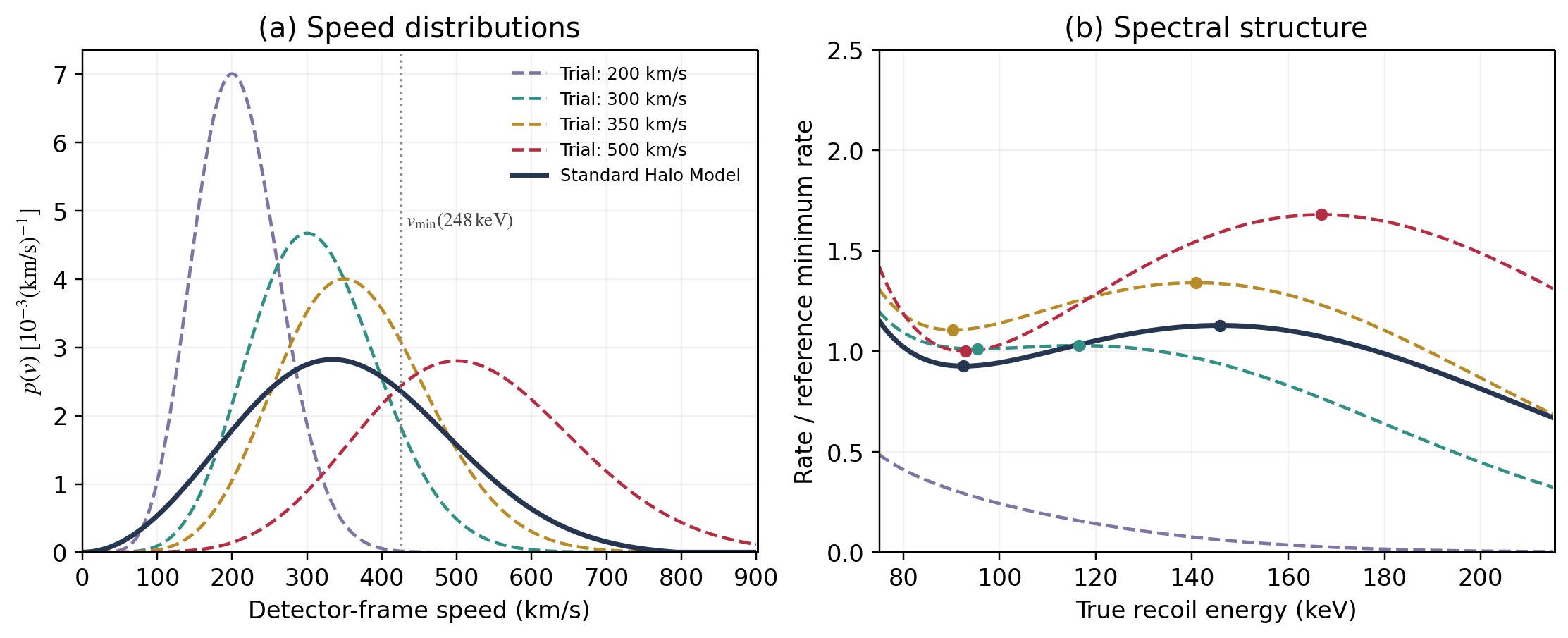}
 \caption{(a) Normalized detector-frame speed distributions for
 selected modal speeds in the $k=2$ trial family and for the SHM.
 The dotted vertical line indicates the minimum speed required
 to produce a recoil of $248\,\mathrm{keV}$ in $^{131}\mathrm{Xe}$.
 (b) Corresponding isotope-averaged true nuclear recoil spectra
 in xenon near the principal extrema. All rates are normalized
 to the rate at the local minimum of the reference trial
 distribution with $v_{\rm modal}=500\,\mathrm{km\,s^{-1}}$.
 Filled circles identify the extrema satisfying the numerical
 rise and separation criteria. The masses are fixed at
 $m_\chi=300\,\mathrm{GeV}$ and $M=0.3\,\mathrm{GeV}$.}
 \label{fig:halo_velocity_comparison}
\end{figure}

Figure~\ref{fig:halo_velocity_comparison} shows that replacing
the trial distribution by the SHM preserves the non-monotonic
structure at the reference masses. We obtain
\begin{equation}
 E_{\min}^{\rm SHM}\simeq92.56\,\mathrm{keV},
 \qquad
 E_{\max}^{\rm SHM}\simeq145.73\,\mathrm{keV}.
\end{equation}
The fractional rise from the minimum to the secondary maximum,
\begin{equation}
 \mathcal C=
 \frac{r_{\rm Xe}(E_{\max})}{r_{\rm Xe}(E_{\min})}-1,
 \label{eq:halo_spectral_contrast}
\end{equation}
decreases from $67.98\%$ for the reference trial distribution
to $21.89\%$ for the SHM. As an additional sensitivity check,
at the same particle masses and fixed $v_h$ and $v_{\rm esc}$,
we evaluate detector speeds of 235, 250, and
$265\,\mathrm{km\,s^{-1}}$. The resulting minima lie between
92.38 and $92.79\,\mathrm{keV}$ and the secondary maxima between
143.71 and $147.66\,\mathrm{keV}$ at these sampled speeds.
These calculations do not constitute an annual average.

\begin{figure}[!htbp]
 \centering
 \includegraphics[draft=false,width=\linewidth]{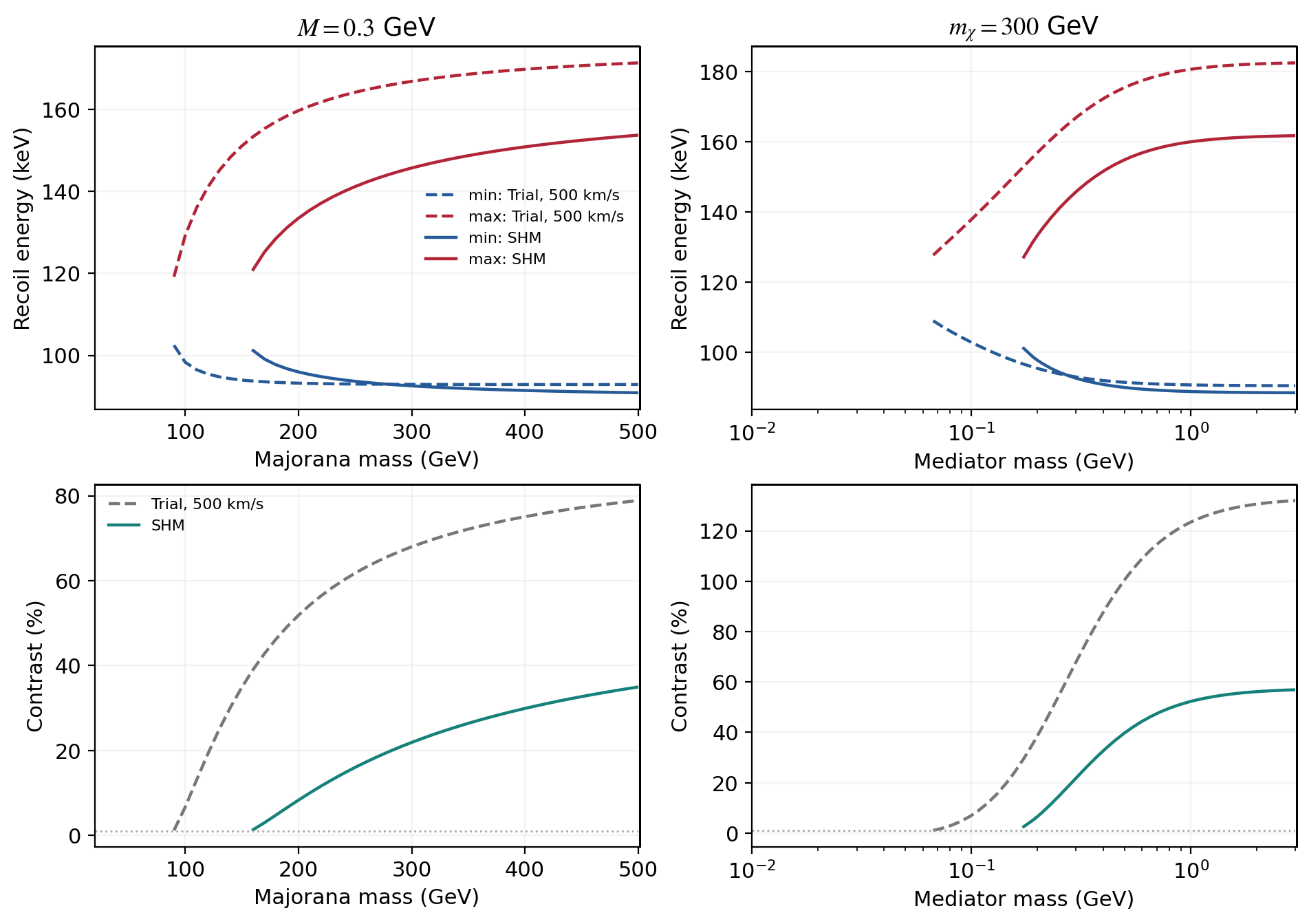}
 \caption{Dependence of the spectral extrema (upper panels)
 and their fractional contrast (lower panels) on the Majorana
 fermion mass at fixed $M=0.3\,\mathrm{GeV}$ (left) and on the
 dark-photon mass at fixed $m_\chi=300\,\mathrm{GeV}$ (right).
 Dashed curves correspond to the reference $k=2$ trial distribution
 with $v_{\rm modal}=500\,\mathrm{km\,s^{-1}}$, and solid curves
 to the SHM with $v_d=250\,\mathrm{km\,s^{-1}}$.
 The dotted horizontal lines in the lower panels indicate the
 $1\%$ contrast criterion. Curves are shown only where both
 extrema satisfy the numerical rise and separation criteria.}
 \label{fig:mass_scan_shm_slices}
\end{figure}

Figure~\ref{fig:mass_scan_shm_slices} compares the
independent mass variations for the reference trial distribution
and the SHM. At fixed $M=0.3\,\mathrm{GeV}$, increasing
$m_\chi$ from 300 to $500\,\mathrm{GeV}$ in the SHM shifts
the minimum from 92.56 to $90.88\,\mathrm{keV}$ and the secondary
maximum from 145.73 to $153.73\,\mathrm{keV}$, while the contrast
increases from $21.89\%$ to $34.94\%$. This behavior is consistent
with the increase in the reduced mass $\mu_{\chi A}$, which
lowers the minimum incident speed at a fixed recoil energy.

At fixed $m_\chi=300\,\mathrm{GeV}$, the effect of varying
the mediator mass is also significant. Increasing $M$ from
0.3 to $3\,\mathrm{GeV}$ in the SHM shifts the minimum from
92.56 to $88.41\,\mathrm{keV}$ and the secondary maximum from
145.73 to $161.70\,\mathrm{keV}$. Over the same variation the
contrast increases from $21.89\%$ to $56.92\%$. The enhancement
of the secondary maximum is consistent with the weakening
of the relative suppression of large momentum transfers by the
mediator propagator as $M$ increases.

Repeating the two-dimensional scan of Sec.~\ref{sec:universality}
for the SHM, we find that the principal minimum--maximum pair
satisfies the criteria at 1378 of the 3430 sampled points, compared
with 1975 for the reference trial distribution.

Within the domain in Eq.~\eqref{eq:universal_domain}, all 899 sampled mass pairs ($100\%$) retain the structure for the SHM,
with extrema in the intervals
\begin{equation}
\begin{split}
 87.25 &\lesssim E_{\min}^{\rm SHM}/\mathrm{keV}
       \lesssim95.95,\\
 133.48 &\lesssim E_{\max}^{\rm SHM}/\mathrm{keV}
       \lesssim169.74.
\end{split}
\label{eq:shm_mass_plane_extrema}
\end{equation}
Although the SHM preserves the structure throughout this sampled heavy-mass domain, its contrast is reduced relative to the reference trial distribution. The broader scan contains fewer resolved pairs under the SHM.

\begin{figure}[!htbp]
 \centering
 \includegraphics[draft=false,width=\linewidth]{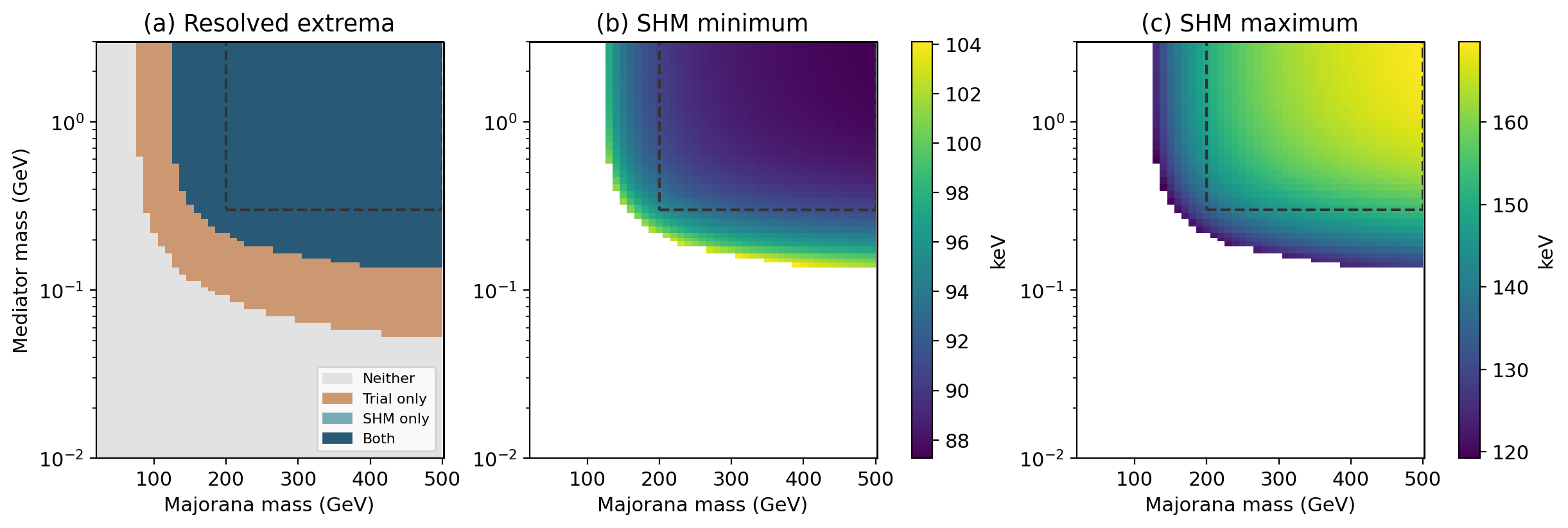}
 \caption{Two-dimensional mass-plane analysis on the same 3430
 sampled mass pairs for both velocity distributions.
 (a) Regions in which the principal minimum--maximum pair
 satisfies the numerical rise and separation criteria for
 the reference trial distribution, the SHM, or both.
 (b) Position of the local minimum for the SHM.
 (c) Position of the secondary maximum for the SHM.
 Blank regions in panels (b) and (c) indicate the absence
 of a pair satisfying the numerical criteria.
 The dashed rectangle identifies the domain
 $200\leq m_\chi/\mathrm{GeV}\leq500$ and
 $0.3\leq M/\mathrm{GeV}\leq3$.}
 \label{fig:mass_scan_shm_plane}
\end{figure}

As shown in Fig.~\ref{fig:mass_scan_shm_plane}, the stability
of the local minimum becomes more pronounced for heavier
mediators. Restricting the domain further to
$200\leq m_\chi/\mathrm{GeV}\leq500$ and
$1\leq M/\mathrm{GeV}\leq3$, the minimum--maximum pair
is present at all 434 sampled points for both distributions.
In the SHM, the extrema then lie within
\begin{equation}
\begin{split}
 87.25 &\lesssim E_{\min}^{\rm SHM}/\mathrm{keV}
       \lesssim90.91,\\
 148.40 &\lesssim E_{\max}^{\rm SHM}/\mathrm{keV}
       \lesssim169.74.
\end{split}
\label{eq:shm_heavy_mediator_extrema}
\end{equation}

The mass and velocity scans suggest that the position of the minimum
is controlled predominantly by the momentum dependence of the xenon
nuclear responses, whereas the secondary maximum and its contrast are
more sensitive to the assumed halo and particle masses. In particular,
the structure persists for the SHM without requiring a detector-frame
modal speed of $500\,\mathrm{km\,s^{-1}}$. This robustness refers to
the sampled mass pairs, the distributions examined, and the specified
numerical criteria, not to exact invariance under arbitrary halo models.

Extensions of the Standard Halo Model motivated
by recent Galactic observations, such as those
discussed in Ref.~\cite{Evans}, provide
further possibilities for testing the astrophysical
robustness of these spectral features.

\FloatBarrier
\section{Spectral comparison with the 248 keV region}
\label{sec:spectral_comparison}

We now compare the theoretical differential recoil rate at different energies, taking 248 keV as the reference energy motivated by the LZ observation.

To quantify the predicted spectral structure, we introduce the normalized differential recoil rate
\begin{equation}
\mathcal{R}(E_R;E_0)
=
\frac{
\displaystyle \frac{dR}{dE_R}(E_R)
}{
\displaystyle \frac{dR}{dE_R}(E_0)
},
\label{eq:spectral_ratio}
\end{equation}
where we choose $E_0=248\,\mathrm{keV}$
as the reference energy. This choice does not imply that $248\,\mathrm{keV}$ corresponds to a maximum of the theoretical spectrum.

For the reference parameters, the numerical ratios are listed in Table~\ref{tab:spectral_ratios}.
\begin{table}[ht]\centering
\caption{Differential rates and ratios relative to 248 keV. Rates are in common relative units.}
\label{tab:spectral_ratios}
\begin{tabular}{ccc}\hline $E_R$ (keV)&$dR/dE_R$&$\mathcal R(E_R;248)$\\\hline
28 & $3.67303\times10^{-5}$ & 30.667\\
92.92 & $1.35366\times10^{-6}$ & 1.130\\
166.86 & $2.27392\times10^{-6}$ & 1.899\\
248 & $1.19771\times10^{-6}$ & 1.000\\
\hline\end{tabular}\end{table}
The rates at the principal minimum and secondary maximum are approximately 1.13 and 1.90 times the reference rate. At 28 keV the enhancement is approximately 30.7.

These results demonstrate that the spectral structure is not characterized by a single recoil energy. Instead, the anapole interaction predicts correlated variations of the differential rate over a broad energy range.

An important consequence follows from Eq.~(\ref{eq:spectral_ratio}). For fixed dark matter mass, mediator mass, and velocity distribution, the model determines the relative spectral rates. An overall normalization of the interaction cannot independently modify the predicted ratios at different recoil energies.

Consequently, if an anapole dark matter contribution is normalized to the differential rate at $248\,\mathrm{keV}$, the model simultaneously predicts its relative strength at lower energies. This provides a quantitative spectral consistency test that does not require introducing arbitrary integration intervals.

The numerical values in Table~\ref{tab:spectral_ratios} refer to the theoretical recoil spectrum and should not be interpreted directly as ratios of observed event counts. A quantitative comparison with LZ data requires incorporating detector efficiency, energy resolution,
exposure, and background contributions.

Nevertheless, the predicted non-monotonic structure provides a characteristic energy-dependent signature that can be investigated in experimental recoil spectra.


\section{Detector-response effects on the anapole recoil spectrum}
\label{sec:detector_response}

The nuclear recoil spectrum derived in the preceding sections is
expressed in terms of the true recoil energy $E_R$. In a xenon
time-projection chamber, however, the recoil energy is reconstructed
from the scintillation and ionization signals produced by the nuclear
recoil. The statistical fluctuations associated with these signals
introduce an energy-dependent dispersion that can modify the spectral
structures predicted by the anapole interaction.

It is therefore important to investigate how the correlation between
the low- and high-energy recoil regions is affected by the
energy-reconstruction process. For this purpose, we use a sample of
10,000 simulated xenon nuclear recoil events generated with NEST \cite{Szydagis:2021} and
stored in the numerical data file \texttt{LZ\_10000.txt}.
For each event, the simulation provides the true recoil energy,
the number of scintillation photons and ionization electrons,
and the corresponding corrected detector signals.

\subsection{Energy reconstruction}

The scintillation and ionization signals provide complementary
information about the energy deposited by a nuclear recoil.
We combine these signals through the observable
\begin{equation}
Q=\frac{S1_c}{g_1}+\frac{S2_c}{g_2},
\label{eq:combined_quanta}
\end{equation}
where $S1_c$ and $S2_c$ denote the corrected detector signals,
and the gain parameters specified in the simulation are
\begin{equation}
g_1=0.1122,
\qquad
g_2=34.0224.
\label{eq:nest_gains}
\end{equation}

For nuclear recoils, the relation between the combined observable
$Q$ and the recoil energy is generally nonlinear, since the
production of detectable quanta depends on the energy deposited
by the recoiling nucleus. To account for this dependence, we
construct an empirical calibration function from the simulated
events, defining the reconstructed energy as
\begin{equation}
E_{\rm rec}=\mathcal C(Q),
\label{eq:empirical_calibration}
\end{equation}
where $\mathcal C$ is obtained by monotonic interpolation of the
median values of $Q$ and $E_R$ in successive 10 keV true-energy intervals,
using shape-preserving cubic interpolation. This procedure
establishes the relation between the combined detector observable
and the reconstructed recoil energy while retaining the
event-by-event fluctuations of the scintillation and ionization
signals.

The dispersion associated with these fluctuations can be
characterized by introducing the reconstructed-energy residual
\begin{equation}
\delta E=E_{\rm rec}-E_R.
\label{eq:energy_residual}
\end{equation}
Rather than assuming a Gaussian distribution for this quantity,
we characterize its width through the percentile estimator
\begin{equation}
\sigma_{\rm eff}(E_R)
=
\frac{P_{84}(\delta E)-P_{16}(\delta E)}{2},
\label{eq:effective_resolution}
\end{equation}
where $P_{16}$ and $P_{84}$ denote the corresponding percentiles
of the residual distribution.

For simulated events with true recoil energies between
240 and 250 keV, this procedure yields
\begin{equation}
\sigma_{\rm eff}(245\,{\rm keV})
\simeq 10.1\,{\rm keV}.
\label{eq:resolution_245}
\end{equation}
The energy dependence of this effective resolution is shown
in the upper panel of Fig.~\ref{fig:nest_response}.
It characterizes the dispersion associated with the simulated
energy-reconstruction procedure and provides the starting
point for investigating its effects on the theoretical
recoil spectrum.

\subsection{Folding of the theoretical spectrum}

Having established the relation between the true and
reconstructed recoil energies, we now examine how the
simulated detector response modifies the spectral distribution
derived in the preceding sections. To this end, we denote
the theoretical differential recoil rate obtained from the
nuclear response functions by
\begin{equation}
r(E_R)=\frac{dR_\chi}{dE_R}.
\label{eq:theoretical_rate_nest}
\end{equation}

The corresponding reconstructed spectrum is obtained by
folding this rate with the conditional energy-response
distribution,
\begin{equation}
\frac{dR_{\rm rec}}{dE_{\rm rec}}
=
\int dE_R\,
K(E_{\rm rec}|E_R)\,
r(E_R),
\label{eq:response_convolution}
\end{equation}
where $K(E_{\rm rec}|E_R)$ describes the probability density
for reconstructing an energy $E_{\rm rec}$ when the true
nuclear recoil energy is $E_R$.

In the present calculation, the convolution is evaluated
directly from the simulated nuclear recoil events, rather
than imposing a Gaussian form on the response distribution.
This approach incorporates the statistical properties of
the scintillation and ionization signals into the reconstructed
spectrum. More explicitly, each simulated event $i$,
characterized by a true energy $E_i$ and a reconstructed
energy $E_{{\rm rec},i}$, is assigned a statistical weight
proportional to the theoretical differential recoil rate,
\begin{equation}
w_i\propto r(E_i).
\label{eq:nest_weights}
\end{equation}

Since the generated true-energy distribution is approximately
uniform, this weighting provides a Monte Carlo estimate of
the convolution in Eq.~(\ref{eq:response_convolution}).
More generally, for a nonuniform simulation density
$p_{\rm sim}(E_R)$, the corresponding statistical weight
is proportional to $r(E_i)/p_{\rm sim}(E_i)$.

We retain simulated events with true recoil energies between
10 and 270 keV and valid reconstructed energies, so that
the calculation accounts for energy migration originating
within this interval. The weighted events are subsequently
accumulated in reconstructed-energy bins of width
$\Delta E=5$ keV.

\begin{figure}[!htbp]
\centering
\includegraphics[width=0.78\columnwidth]
{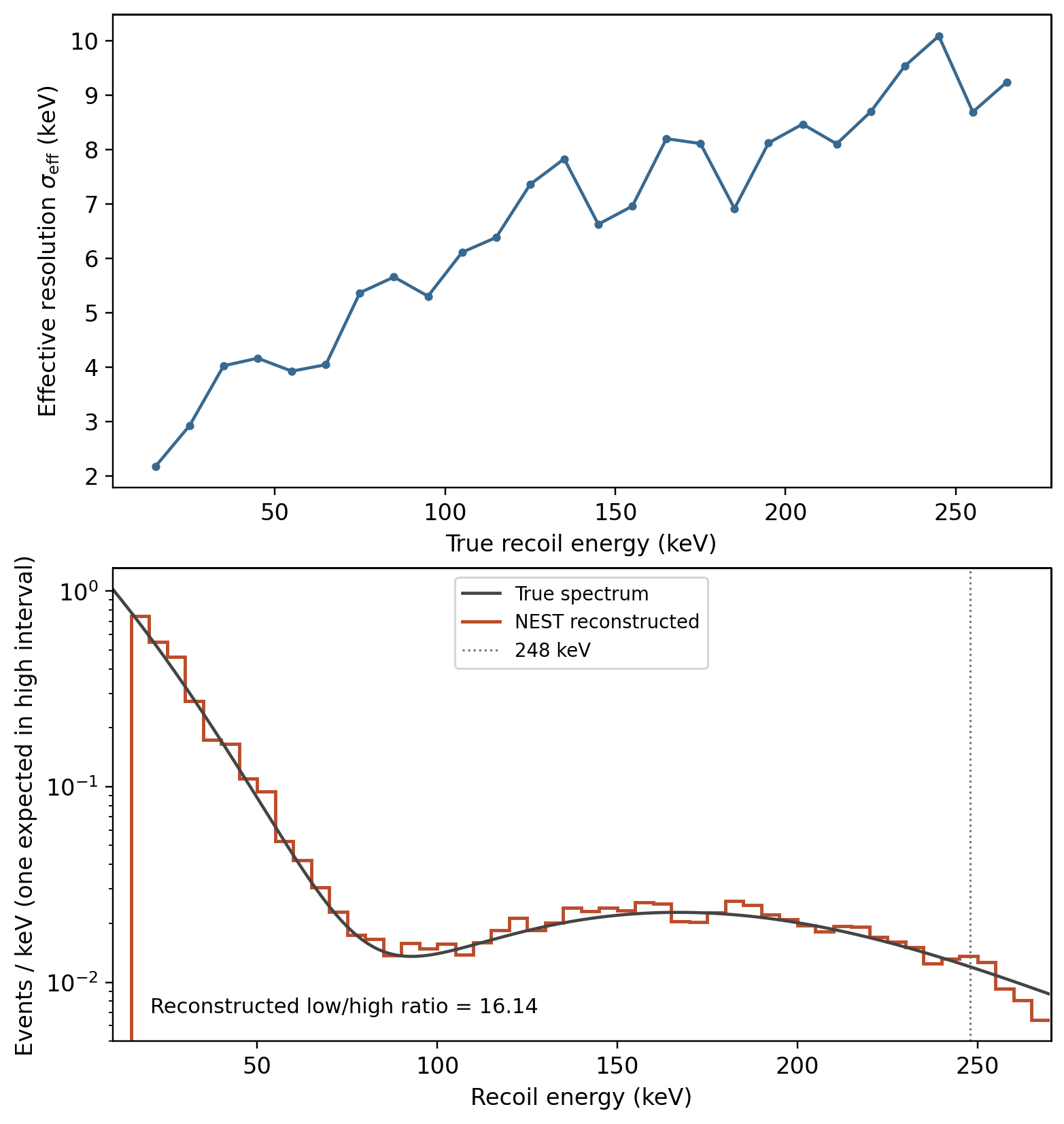}
\caption{Energy-reconstruction effects on the anapole
nuclear recoil spectrum obtained from 10,000 simulated
xenon nuclear recoil events generated with NEST.
The upper panel shows the effective energy resolution
as a function of the true recoil energy.
The lower panel compares the theoretical and reconstructed
spectra, each normalized separately to one expected event between 200 and 270 keV in its corresponding energy variable.
The vertical dotted line indicates the reference energy
of 248 keV.
Under this conditional normalization, the reconstructed
spectrum predicts approximately 16.1 signal events
between 15 and 200 keV.}
\label{fig:nest_response}
\end{figure}

For the reference parameters introduced in Sec.~IV,
\begin{equation}
m_\chi=300\,{\rm GeV},
\qquad
M=0.3\,{\rm GeV},
\qquad
k=2,
\label{eq:nest_reference_parameters}
\end{equation}
the resulting reconstructed spectrum is shown in the lower
panel of Fig.~\ref{fig:nest_response}.

The comparison between the theoretical and reconstructed
spectra allows us to examine the redistribution of the
spectral weight induced by energy reconstruction.
In particular, the substantial contribution at lower
recoil energies remains present after incorporating the
simulated detector response. This observation motivates
a quantitative comparison of the integrated signal yields
in the low- and high-energy regions.

\subsection{Low- and high-energy spectral weights}

The reconstructed spectrum provides a natural framework
for investigating one of the central questions of this work:
the relation between a possible anapole contribution to
high-energy nuclear recoils and the accompanying signal
at lower energies. To quantify this relation, we introduce
the integrated signal yield in a reconstructed-energy
interval $[a,b]$,
\begin{equation}
N_{[a,b]}
=
\int_a^b dE_{\rm rec}\,
\frac{dN_\chi}{dE_{\rm rec}}.
\label{eq:reconstructed_counts}
\end{equation}

For fixed particle masses, nuclear response functions,
and dark matter velocity distribution, the relative
spectral weights are independent of the overall
normalization of the interaction. We exploit this property
by introducing the conditional normalization
\begin{equation}
N_{[200,270]}=1,
\label{eq:high_energy_normalization}
\end{equation}
where the integration limits are expressed in keV.
This condition defines a reference signal yield in the
high-energy region rather than an experimental determination
of the dark matter event rate.

Once this normalization is specified, the reconstructed
spectrum determines the corresponding signal yield at
lower energies. For the reference parameters considered
here, we obtain
\begin{equation}
N_{[15,200]}\simeq 16.14,
\label{eq:low_energy_events}
\end{equation}
which can equivalently be expressed through the
dimensionless spectral ratio
\begin{equation}
\frac{N_{[15,200]}}{N_{[200,270]}}
\simeq 16.14.
\label{eq:nest_integrated_ratio}
\end{equation}

Thus, within the simulated energy response, an anapole
signal normalized to one expected event between
200 and 270 keV is accompanied by approximately
16.1 expected signal events between 15 and 200 keV.

The physical significance of this result is that the
signal contributions in the two energy regions cannot
be adjusted independently by an overall rescaling of
the interaction strength. Their relative magnitude is
determined by the particle masses, the nuclear response
functions, the velocity distribution, and the
energy-reconstruction process.

\subsection{Physical implications}

The simulated detector response redistributes the spectral weight without removing the substantial low-energy contribution. The integrated ratio in Eq.~(\ref{eq:nest_integrated_ratio}) thus complements the true-energy extrema: it relates two reconstructed-energy regions independently of the overall coupling normalization. We now examine whether the coupling strength needed for an appreciable high-energy yield is consistent with independent dark-photon constraints.

\section{Absolute recoil yields and dark-sector constraints}
\label{sec:absolute_rates}

Approximate universality concerns spectral shape rather than absolute normalization. To examine absolute yields, we adopt a local dark matter density of $0.3~\mathrm{GeV/cm^3}$ and the LZ extended-window exposure of 2.84 tonne-years \cite{LZ}, retaining the same phenomenological speed distribution. The calculated signal yields are before the full experimental event selection and without backgrounds.

At leading order in kinetic mixing the recoil rate is proportional to $(g_\chi\xi)^2$. For the approximately uniform NEST true-energy sample (10--300 keV), the yield in a reconstructed-energy interval $D$ is estimated as
\begin{equation}
N_D=\mathcal E\frac{290~\mathrm{keV}}{10000}
\sum_{i\,\mathrm{retained}}r_{\rm Xe}(E_i)\,
\mathbf 1_{E_{{\rm rec},i}\in D}
=(g_\chi\xi)^2\mathcal I_D(m_\chi,M),
\label{eq:absolute_yields}
\end{equation}
where $\mathcal E$ is exposure; the retained events originate in 10--270 keV and have valid reconstructed energies. We denote $L=[15,200]$ and $H=[200,270]$ (keV), counting the shared endpoint once. Migration from outside the retained true-energy interval is not modeled. A reference expectation of one event in $H$ fixes
\begin{equation}
|g_\chi\xi|=\mathcal I_H^{-1/2}.
\label{eq:required_coupling}
\end{equation}
For the original masses, $\mathcal I_H\simeq3.079\times10^{12}$ and the required product is $5.70\times10^{-7}$.

\subsection{Visible dark-photon limits and perturbative unitarity}

We use the supplied visible dark-photon exclusion curves from \texttt{DarkCast} \cite{Ilten:2018,Baruch:2022}; for a review of dark-photon phenomenology see Ref.~\cite{Fabbrichesi:2020}. In the scanned range $M<2m_\chi$, decay to two Majorana particles is kinematically forbidden. We identify the visible vector coupling with $eQ_f\xi$ to leading order, assuming no additional accessible hidden-sector decay channels. The supplied direct-search curves are interpolated logarithmically between valid data points without extrapolation; anomalous-magnetic-moment regions are not included. Let $\xi_{\rm sup}(M)$ denote the supremum of mixing values not excluded by this subset of visible searches.

For the physical axial vertex we further impose the single-mediator perturbative-unitarity condition \cite{Kahlhoefer:2015}
\begin{equation}
|g_\chi|\leq g_{\rm u}=\sqrt{\frac{\pi}{2}}\frac{M}{m_\chi}.
\label{eq:unitarity_axial}
\end{equation}
This condition is adopted for the simplified massive axial-vector model; additional degrees of freedom in a gauge-invariant completion may introduce further restrictions or change the phenomenology. The conditional event-yield supremum is
\begin{equation}
N_D^{\rm sup}=\mathcal I_D(m_\chi,M)
[g_{\rm u}(m_\chi,M)\xi_{\rm sup}(M)]^2.
\label{eq:supremum}
\end{equation}
At the reference masses, $g_{\rm u}\simeq1.25\times10^{-3}$ and $\xi_{\rm sup}\simeq1.22\times10^{-4}$ give $N_H^{\rm sup}\simeq0.0714$. These parameters cannot reach an expectation of one event under the adopted constraints, although observing one event as a statistical fluctuation is not excluded.

\subsection{Mass-plane analysis}

\begin{figure}[!htbp]
\centering
\includegraphics[width=0.98\columnwidth]{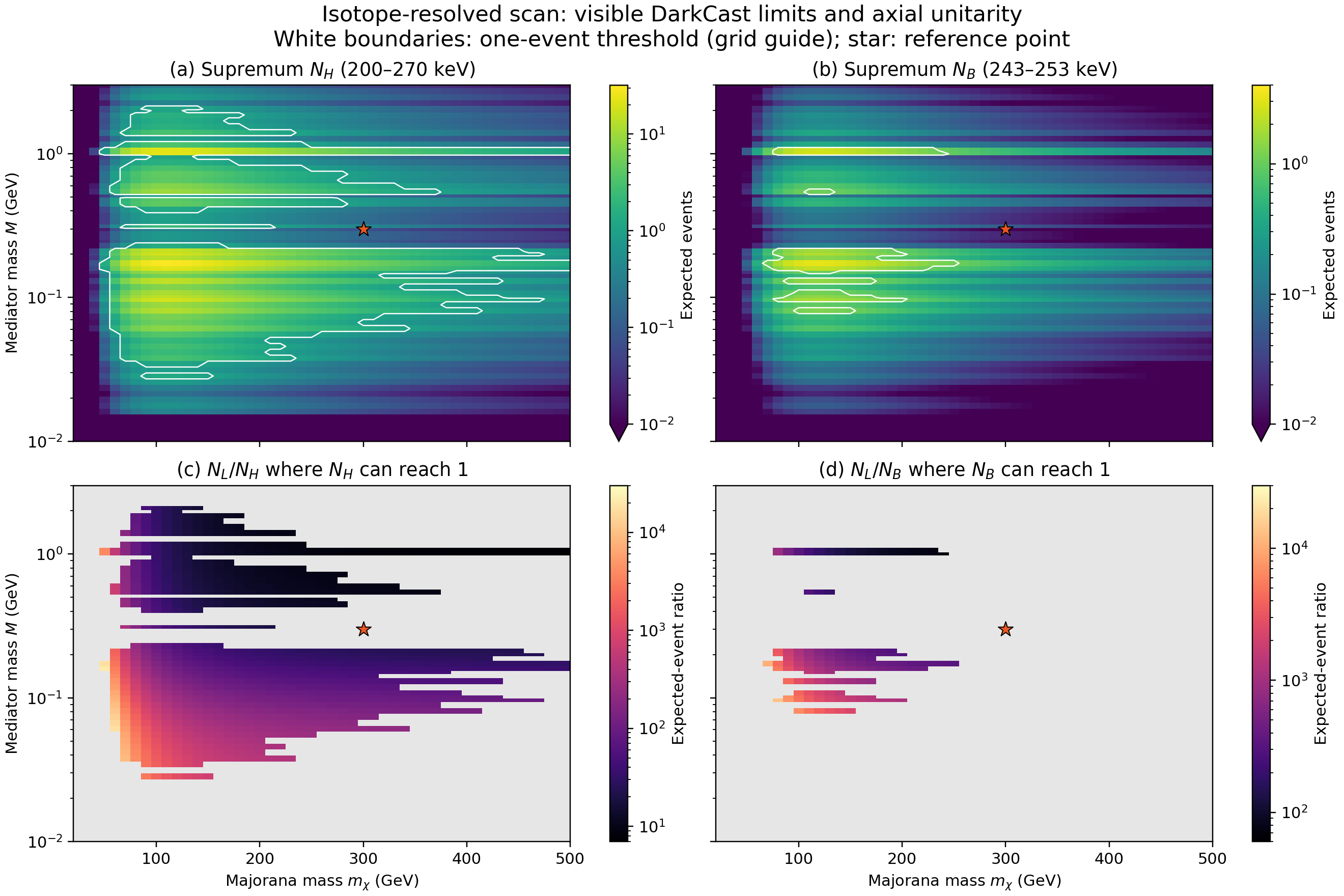}
\caption{Isotope-resolved mass-plane scan under the visible DarkCast bounds and axial unitarity condition. Upper panels: reconstructed yield suprema in $H$ and the illustrative interval $B=[243,253]$ keV. White curves guide the eye at the one-event threshold. Lower panels: low-to-high and low-to-$B$ yield ratios, restricted to sampled points where the corresponding high-energy yield can reach one. The star denotes the reference masses.}
\label{fig:massplane}
\end{figure}

Figure~\ref{fig:massplane} summarizes the 3430 sampled mass pairs. Under the adopted conditions, 1079 points have $N_H^{\rm sup}\geq1$. At fixed $M=0.3$ GeV none of the sampled Majorana masses reaches that criterion; the largest yield is approximately 0.381 near $m_\chi=110$ GeV. Mediator masses near 1 GeV can instead produce larger high-energy yields while retaining the spectral structure. These are discrete-grid counts, not statistically defined allowed parameter-volume fractions.

We also examine $B=[243,253]$ keV as an illustrative diagnostic centered on the reference recoil, not an official LZ selection window. Only 149 points meet $N_B^{\rm sup}\geq1$. Examples A and B in Table~\ref{tab:alternatives} minimize, respectively, $N_L/N_H$ among sampled points satisfying the broad yield criterion and $N_L/N_B$ among those satisfying the narrow criterion. Both preserve a well-developed non-monotonic spectrum.

\begin{table}[htbp]
\centering
\caption{Reference masses and illustrative alternatives. Event-yield suprema are conditional on Eq.~(\ref{eq:supremum}).}
\label{tab:alternatives}
\begin{tabular}{lccc}\toprule
 & Reference & A & B\\\midrule
$m_\chi$ (GeV) & 300 & 500 & 240\\
$M$ (GeV) & 0.3 & 1.054 & 1.0\\
$E_{\min}$ (keV) & 92.92 & 90.68 & 90.69\\
$E_{\max}$ (keV) & 166.86 & 185.88 & 176.94\\
$N_H^{\rm sup}$ & 0.0714 & 1.099 & 7.725\\
$N_B^{\rm sup}$ & 0.00916 & 0.151 & 1.024\\
$N_L/N_H$ & 16.14 & 7.52 & 9.59\\\bottomrule
\end{tabular}
\end{table}

\begin{figure}[!htbp]
\centering
\includegraphics[width=0.95\columnwidth]{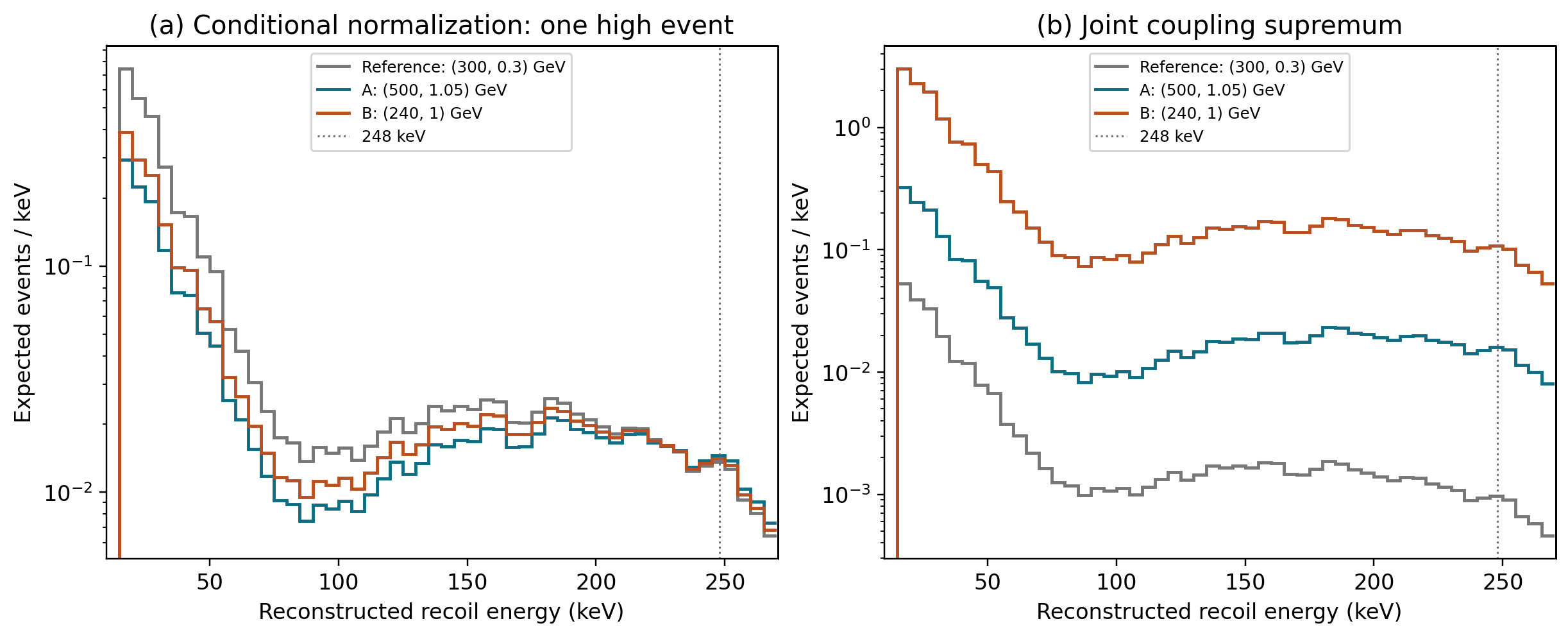}
\caption{Reconstructed spectra for the three parameter sets in Table~\ref{tab:alternatives}. Left: conditional normalization to one expected event in $H$. Right: normalization at the joint coupling supremum. The reference curve in the left panel is hypothetical because its supremum in $H$ is below one.}
\label{fig:comparison_points}
\end{figure}

For example B, normalization to one expected event in the narrow interval would imply approximately 72.4 expected recoils in $L$ before selection. Thus attaining a high-energy yield does not establish compatibility with the LZ recoil data. The accompanying population, experimental selection, backgrounds, and halo assumptions must be incorporated in a likelihood to assess the interpretation. No statistical LZ exclusion or identification of the observed recoil with dark matter is inferred from the one-event criterion.

\section{Discussion and Conclusions}
\label{sec:conclusions}

The anapole interaction generated by a massive dark photon
induces a characteristic non-monotonic nuclear recoil
spectrum in xenon. The principal result of this work is
the approximate universality of the local spectral minimum
under variations of the dark matter mass, the mediator
mass, and the incident velocity distribution.

For the reference phenomenological distribution, the
minimum remains between 90.42 and 93.22 keV throughout
the 899 sampled mass pairs in the domain
$200\leq m_\chi/\mathrm{GeV}\leq500$ and
$0.3\leq M/\mathrm{GeV}\leq3$.
When the Standard Halo Model is adopted, the non-monotonic
structure persists at all 899 of these points, with the
minimum lying between 87.25 and 95.95 keV. The corresponding
secondary maxima range from 159.73 to 187.60 keV for the
reference trial distribution and from 133.48 to 169.74 keV
for the Standard Halo Model.
For mediator masses between 1 and 3 GeV, the structure
is present at all 434 sampled mass pairs for both
velocity distributions.

At the reference masses, the orbital--spin interference
is destructive near the minimum and enhances the
non-monotonic structure: the fractional rise from the
minimum to the secondary maximum is 67.98\% for the
reference trial distribution and 21.89\% for the Standard
Halo Model. The relative stability of the minimum suggests
that its position is predominantly controlled by the
momentum dependence of the xenon nuclear responses,
whereas the position and contrast of the secondary
maximum are more sensitive to the particle masses and
astrophysical inputs. The tendency toward a common normalized
spectrum in the heavy-particle limits provides a
physical explanation for this behavior. In particular,
the persistence of the spectral structure under the
Standard Halo Model demonstrates that a modal speed
of $500\,\mathrm{km\,s^{-1}}$ is not required.

Energy reconstruction with NEST preserves the relation
between the high- and low-energy signal components.
For the reference masses and phenomenological velocity
distribution, the reconstructed yield ratio is 16.14.
The spectral extrema and the integrated yield ratio
therefore constitute complementary observables that
are independent of the overall interaction normalization.

Absolute normalization imposes a separate constraint.
Under the adopted visible dark-photon bounds and axial
unitarity condition, the reference mass combination
yields at most approximately 0.0714 expected events
between 200 and 270 keV for the reference velocity
distribution. Alternative mass combinations around
a 1 GeV mediator preserve the characteristic spectral
structure and can produce one expected high-energy
recoil, while predicting an accompanying low-energy
population.

The correlation between these two energy regions,
together with the stability of the spectral minimum,
provides a way to test the anapole dark matter
hypothesis. A quantitative comparison with experimental
data requires incorporating detector acceptance,
backgrounds, and astrophysical uncertainties into
a statistical likelihood. Our results characterize
the spectral predictions of the model without
assigning a dark matter origin to the observed
LZ recoil. For other interpretations of this event,
see Ref.~\cite{Chattaraj:2026hui}.
\paragraph{Computational implementation and reproducibility.}

The numerical calculations reconstruct the isotope-resolved
GCN xenon responses directly in the proton--neutron basis
from the original one-body density matrices distributed
with \texttt{dmscatter}~\cite{Gorton:2022}. The ordered
orbital--spin contraction in Eq.~\eqref{eq:corrected_kernel}
uses the appropriate momentum-transfer convention; nuclear
spin averages and mass fractions are applied separately
for each isotope. The radial integrals are checked by
increasing the quadrature order from 160 to 240 points.
The subsequent calculations are implemented in Python
and include the mass-plane analysis,
the modal-speed scan, the comparison with the Standard
Halo Model, and the energy-reconstruction procedure using
the NEST sample~\cite{Szydagis:2021}. The nuclear response
kernels, numerical scripts, input data, and results of
the parameter scans are provided as supplementary material.
The absolute recoil yields are conditional predictions
under the adopted particle-physics and astrophysical
assumptions, rather than the results of a full LZ
likelihood analysis. As an additional consistency check, the numerical results
were independently reproduced using a C++ implementation
developed with the assistance of AI,
confirming the results of the original Python calculations.
\section*{Acknowledgments}
 This  research (J.G.)  was supported  by DICYT  (USACH) under
Grant No.~042531GR\_REG. N. A. thanks the University of Chile. F.M. was supported by DICYT (USACH) under Grant No.~042531 MF\_REG.

\makeatletter
\let\auto@bib@innerbib\@empty
\makeatother

\end{document}